\documentclass[%
 reprint,
 onecolumn,
 prfluids,
superscriptaddress,
frontmatterverbose, 
 amsmath,amssymb,
 aps,
]{revtex4-2}
\usepackage{graphicx}
\usepackage{dcolumn}
\usepackage{bm}
\usepackage[mathlines]{lineno}

\usepackage{xcolor}
\begin{document}


\title{Streamwise twin liquid jets in supersonic crossflow: Jet spacing, interaction regimes, and droplet formation}
\author{Ramana Kukkarasi}
\altaffiliation[Also at ]{CORIA-UMR 6614, Université de Rouen Normandie, Saint-Étienne-du-Rouvray, France}
\affiliation{Department of Mechanical Engineering, Indian Institute of Science, Bengaluru, India 560012}

\author{S. Deivandren}
\email{Contact author: dskumar@iisc.ac.in}
\affiliation{Department of Aerospace Engineering, Indian Institute of Science, Bengaluru, India 560012}

\author{R.N. Govardhan}
 \email{Contact author: rng@iisc.ac.in}
\affiliation{Department of Mechanical Engineering, Indian Institute of Science, Bengaluru, India 560012}

\date{\today}

\begin{abstract}
This work examines how the breakup mechanisms and final droplet sizes of twin liquid jets in a supersonic crossflow ($M_\infty=2.5$) differ from those of an equivalent single jet ($SJ$) as the streamwise jet spacing ($s_x/D$) changes. Near the injector, before the jets interact, the windward surface of the upstream jet ($UJ$) develops Rayleigh--Taylor instability (RTI) waves driven by crossflow acceleration, whereas the shielded leeward surface of $UJ$ and both surfaces of the downstream jet ($DJ$) develop Kelvin--Helmholtz instability (KHI) waves driven by the jet injection velocity, for all $s_x/D$. Further downstream, $s_x/D$ controls the interaction between the jets and the shielding of $DJ$ by $UJ$, and three interaction regimes are identified. In the close-spacing regime ($s_x/D\leq7$), $UJ$ shields and merges with $DJ$, forming a thick streamwise-elongated jet. In the large-spacing regime ($s_x/D>10$), $UJ$ atomizes before reaching $DJ$, so the jets barely interact. In both regimes the jet breakup behavior is close to that of $SJ$, with droplets forming mainly through acceleration-driven, ligament-mediated breakup of liquid clumps and droplet sizes following a gamma distribution. In the moderate-spacing regime ($7<s_x/D\leq10$), $DJ$ deforms more in the spanwise direction and penetrates farther. This drives catastrophic breakup through direct RTI, which gives much smaller droplets with a narrow size distribution that departs from the gamma distribution model. These results point to an optimal spacing range for twin-jet atomization, with implications for multi-port fuel injection in scramjet combustors and similar high-speed propulsion systems.

\end{abstract}

\maketitle

\section{Introduction}\label{sec:introduction}

\begin{figure}
\centering
\includegraphics[width=0.75\linewidth]{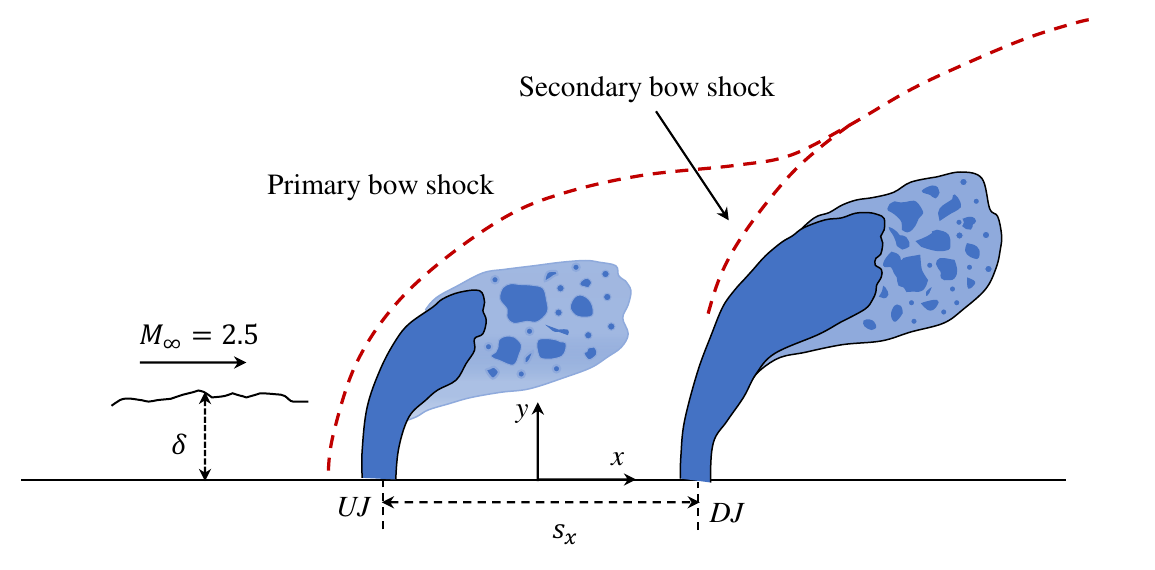}
\caption{Schematic of streamwise twin liquid jet injection into supersonic crossflow showing the main parameters and features. The upstream ($UJ$) and downstream ($DJ$) jet breakup and subsequent spray/droplet formation are highlighted. Here, $s_x$ is the jet-to-jet separation distance between $UJ$ and $DJ$. The coordinate axis $x$ and $y$ represents the streamwise/crossflow and transverse direction, respectively.}
\label{fig:twin-jet schematic}
\end{figure}

Jet injection into high-speed crossflow has wide-ranging applications in propulsion systems, including fuel injection and mixing in scramjet engines, wet compression, and film cooling of gas turbines. Multi-port fuel injection is commonly used in scramjet combustors to enhance mixing and thrust, but it is considerably more complex than the single-jet ($SJ$) case owing to additional interactions between the jets and their shock structures. The twin-jet configuration serves as a fundamental idealization of larger injector arrays for understanding these interactions. As illustrated in Fig.~\ref{fig:twin-jet schematic}, the upstream jet ($UJ$) generates a primary bow shock while the downstream jet ($DJ$) forms a secondary shock, and their interaction significantly alters the downstream velocity field and spray characteristics. Since $DJ$ is shielded from the full crossflow momentum, it penetrates farther than $UJ$ \citep{sathiyamoorthy2020penetration,maikap2025flow}. This enhances the interaction of its column with the crossflow, particularly where its spray extends beyond the periphery of the $UJ$ spray, and produces a distinct spray. 
As in gaseous jets, this interaction is expected to depend strongly on the jet spacing ($s_x/D$) \citep{S.H.lee2006characteristics,sharmaeshwaranIITH2020determination,smink2026numerical}. A comparable spacing dependence is documented for tandem droplets at lower Weber numbers, where close spacing produces a merged, less disintegrated liquid core, while moderate to large spacing promotes more effective breakup \citep{kekesi2019interaction,wang2021experimental,peng2025three}. Despite the practical necessity of multi-port injection, twin-jet studies in crossflow remain limited and mostly concern gaseous jets \citep{S.H.lee2006characteristics,takahashi2010extended,pudsey2015behavior,zhao2019large,maikap2025flow,smink2026numerical}; the few twin liquid jet studies have focused on jet penetration height and its unsteadiness \citep{sathiyamoorthy2020penetration,mvv2025experimental} rather than on the effect of jet spacing on breakup and droplet formation. The numerical study of \citet{zhao2022numerical} investigated $UJ$ and $DJ$ breakup at a fixed jet spacing but did not examine the effect of spacing itself. Consequently, how jet spacing governs instability development, jet breakup, and the resulting droplet sizes in twin liquid jets remains unclear. The present work addresses this gap through experiments on streamwise twin liquid jets at $M_\infty = 2.5$, with systematic variation of $s_x/D$ to characterize how breakup morphology, surface instabilities, penetration, and droplet size vary with $s_x/D$ and differ from the $SJ$ case.

The flow field of streamwise wall-mounted twin cylinders of unequal height bears similarities to that of twin-jets, though liquid jets additionally deform and atomize, unlike rigid cylinders. Flow field measurements by \citet{essel2023effects} show the significant influence of shielding by the upstream cylinder on the overall flow field, while \citet{ouedraogo2023unsteady} reported the influence of cylinder spacing on flow field development for unequal height wall-mounted twin cylinders, identifying three flow regimes characterized by downwash, upwash, and the impingement of downwash on the downstream cylinder. Similarly, the shielding of $UJ$ and its interaction with $DJ$ in supersonic crossflow are governed by the relative spacing, $s_x/D$, and analogous flow features such as downwash impingement likely persist in the inter-jet region, influencing breakup and droplet formation. Such details can be inferred from total kinetic energy, pressure, and vorticity distribution measurements in the jet spacing region reported for multiple gaseous jet injections into supersonic crossflow \citep{zhao2019large,wang2023numerical}.

Although simpler than the twin-jet configuration, the $SJ$ already involves complex physics. Transverse injection through wall-mounted orifices is an effective method for mixing an injected jet with crossflow air \citep{curran2001scramjet}. As the jet penetrates and bends under the dominant crossflow momentum, the momentum exchange destabilizes the liquid column near the injection location. Rayleigh--Taylor instability (RTI) generates waves on its windward surface, while crossflow shear strips ligaments from its lateral surfaces through Kelvin--Helmholtz instability (KHI) \citep{schetz1980wave,xiao2016large}. Together, RTI and KHI drive the primary breakup of the liquid jet. Jet blockage also generates an upstream bow shock that interacts with the turbulent boundary layer. The resulting shock wave/boundary layer interaction (SWBLI) exhibits low-frequency unsteadiness governed by the upstream boundary layer conditions \citep{ganapathisubramani2007effects}, and in liquid injection it drives self-induced fluctuations in jet mass flow rate and spray unsteadiness \citep{medipati2023liquid}. Jet trajectory, penetration, and atomization depend on the momentum flux ratio ($J$) \citep{linK.C_dropsize2004structures,sathiyamoorthy2020penetration,medipati2023liquid}, fuel properties \citep{erdem&Kontis&sarvanan2014penetration}, injector geometry \citep{gruber1995circular,munuswamythesis2020jet}, and crossflow boundary layer thickness \citep{portz&segal2006penetration,pizzaia&Rossmann2018effect,fries&menon2021turbulent}. Although both gaseous \citep{gruber1995circular,Mingbosun_JFM_trailingvortices2018formation,erdem&Kontis2021experimental,munuswamy&govardhan2022shock} and liquid \citep{schetz&Kush&Joshi1980wave,K.C.lin_penetrationcorrelation2002penetration,xiao2016large,hu2019effects,jones2019liquid,vanyai2019fundamental,zhao2021atomization,fdida2022penetration} jet injection into supersonic crossflow have been studied extensively, these studies have focused mainly on penetration height, and details of spray formation and droplet breakup remain limited \citep{linK.C_dropsize2004structures,C.li_jetinsupersonic2019experimental,medipati2023liquid}.

\begin{figure}
    \centering
    \includegraphics[width=0.54\linewidth]{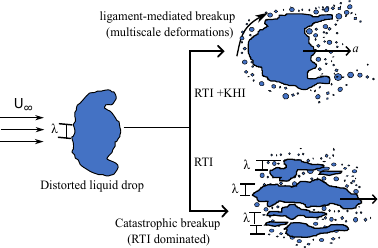}
    \caption{Schematic of liquid drop breakup in high-speed crossflow through the dominant instability modes (KHI and RTI). The initially spherical drop flattens into a disk, and regular waves emerge on its frontal surface and propagate toward the equator. In shear-dominated breakup, these waves are stripped from the bulk liquid through multiscale deformation, and breakup proceeds through a ligament-mediated route assisted by combined KHI and RTI modes \citep{rao2026secondary}. In RTI-dominated accelerative breakup, the wave crests, with a characteristic length scale of the RTI wavelength, break up catastrophically into a fine spray, bypassing the ligament-mediated route \citep{varga2003initial}.}
    \label{fig:drop breakup}
\end{figure}

Much of the current understanding of the instabilities that govern droplet generation in high-speed flow comes from even simpler configurations, notably the interaction of a single liquid drop with high-speed flow, which is considered an ideal configuration for studying breakup morphology and droplet production mechanisms. A large body of literature identifies a common two-stage mechanism of droplet generation for drops and jets in high-speed flows \citep{engel1958fragmentation,pilch1987use,hsiang1992near,liu1997analysis,joseph1999breakup,varga2003initial,xiao2016large,subhamsharma2021shock}. In the first stage, on which the literature broadly agrees, the high-speed gas deforms the primary liquid structure: the front of a drop flattens into a thin disk carrying RTI waves that drive mass from the core toward the equator (Fig.~\ref{fig:drop breakup}), while a jet develops RTI waves along its windward edge. Accounts of the second stage differ between shear-dominated \citep{hsiang1992near,liu1997analysis} and acceleration-dominated breakup \citep{engel1958fragmentation,joseph1999breakup,varga2003initial}. In shear-dominated breakup, the equatorial liquid is stripped into corrugated ligaments through a multiscale deformation process in which KHI and RTI coexist, and the ligaments then break up progressively into droplets through subsecondary breakup \citep{rao2026secondary}. In acceleration-dominated breakup, by contrast, the RTI wave crests break up and accelerate rapidly, producing fine droplets directly and bypassing the ligament-mediated route; the characteristic length scale is then that of the accelerated wave crests, set by the RTI wavelength \citep{varga2003initial}. The relative strength of shear and acceleration thus determines which route dominates droplet production (Fig.~\ref{fig:drop breakup}).

In RTI-dominated breakup of both drops and jets, the degree of flattening is expected to control the number and size of the resulting droplets, since stronger flattening promotes wave-crest breakup and generally yields more, smaller droplets. This is evident in studies of drop breakup \citep{joseph1999breakup,kekesi2019interaction,wang2021experimental} and of a small-diameter liquid jet in a coaxial high-speed gas stream \citep{varga2003initial}. In the latter, KHI waves first form on the jet surface, and RTI then develops on the accelerated wave crests, breaking them up catastrophically in a manner resembling the breakup of an accelerating drop. More recently, \citet{Medipati_Govardhan_Deivandran_Tropea_2025} reported markedly smaller droplets for elliptic liquid jets with the major axis perpendicular, rather than parallel, to the crossflow, indicating that the degree of flattening governs both the breakup mechanism and droplet size. While droplet formation mechanisms and their relation to instability waves are well established for liquid jets in subsonic crossflow and in coaxial configurations \citep{varga2003initial,marmottant2004spray,singh2020instability,varkevisser2024effect}, corresponding models remain unclear for supersonic crossflow injection and are absent for twin liquid jets.

The objective of the present study is to investigate the effect of streamwise jet spacing ($s_x/D$) on jet destabilization and breakup, $UJ$--$DJ$ interactions, and droplet formation for streamwise twin-jet injection into a supersonic crossflow at $M_\infty=2.5$, and to evaluate how splitting the mass flow rate of a single jet between two jets affects spray characteristics relative to an equivalent $SJ$. To this end, $s_x/D$ was varied systematically from 5 to 18 at fixed $J$, with $J$ ranging from 3.7 to 9.7 across experiments. Pulsed laser shadowgraphy, planar laser Mie scattering (PLMS), and particle/droplet image analysis (PDIA) were used to characterize jet breakup and spray development for the twin jets and for a reference $SJ$, whose mass flow rate matched the combined mass flow rate of $UJ$ and $DJ$ to ensure a consistent $J$ for comparison.

The rest of the paper is organized as follows. Section~\ref{sec:experimental details} presents the measurement techniques. Section~\ref{sec:interaction regimes} presents the streamwise twin-jet interactions and classifies the interaction regimes by jet spacing and its effect on penetration height. Section~\ref{instability waves} discusses the influence of $s_x/D$ on the initial instability waves on $UJ$ and $DJ$ and on the droplet formation mechanism. Section~\ref{sec:drop size characteristics} presents the measured droplet size characteristics for different jet spacings, and Section~\ref{sec:conclusion} summarizes the main conclusions.

\section {Experimental details}\label{sec:experimental details}
 \subsection {Experimental facility, flow parameters and test conditions}\label{subsec:facility and test parameters}
All experiments in the present study were carried out in an open-circuit blow-down wind tunnel facility. The details of the wind tunnel facility and characterization of supersonic crossflow in the test section are detailed in \citet{Medipati_Govardhan_Deivandran_Tropea_2025}. The test section dimensions are $15$ cm (width) $\times$ $15$ cm (height) and $100$ cm in streamwise length, and all experiments were performed with a free stream crossflow Mach number of $M_\infty=2.5$. The test section free stream velocity and the boundary layer thickness at the jet injection location were characterized using PIV as $585$ m/s and $8.85$ mm, respectively \citep{munuswamythesis2020jet}. The crossflow turbulence levels in the test section were measured to be less than 1.5\% of the free stream velocity, $U_\infty$. The test section is equipped with transparent windows on the side and top to enable optical access. The streamwise (crossflow), transverse (wall-normal), and spanwise directions are denoted by $x$, $y$, and $z$, respectively. The liquid jets are injected along the transverse ($y$) direction into the oncoming supersonic crossflow ($x$-direction), flush-mounted on the tunnel bottom wall at a streamwise location of 100 mm from the converging-diverging nozzle exit.

A pressurized water tank of 40 L volume is used to inject a water jet into the test section through two identical circular orifices of diameter $D=0.7$ mm, separated by a streamwise gap ($s_x$) varied from 3.5 to 12.6 mm to investigate the influence of $s_x/D$ (from 5 to 18) on twin-jet interactions and spray characteristics. As $s_x/D$ is varied, the origin (0,0) is kept at the center of the two jets, coinciding with the injection location of the equivalent single jet of the same total orifice area, with equivalent diameter $D_{eq}=D\sqrt{2}\approxeq1$ mm. Both orifices of the twin-jet were confirmed by microscope imaging to have identical dimensions within measurement accuracy, with a length-to-diameter ratio of 5. Water enters through a common inlet and splits into the two identical orifices at the wall injection point. The physical properties of water used were: density $\rho_l=997$ kg/m$^3$, surface tension $\sigma=0.072$ N/m, and dynamic viscosity $\mu_l=8.9\times10^{-4}$ Pa-s at $25^\circ$C.

The key dimensionless parameters characterizing the crossflow and jet are the crossflow Mach number,
\begin{equation}\label{eq:Minfinity}
M_\infty = \frac{U_\infty}{\sqrt{\gamma R T_\infty}},
\end{equation}
the momentum flux ratio, $J$, defined as the momentum flux of the jet to that of the crossflow,
\begin{equation}\label{eq:J definition}
    J = \frac{\rho_l {U_l}^2}{\rho_\infty {U_\infty}^2},
\end{equation}
the crossflow Weber number, expressed as the ratio of aerodynamic to surface tension force,
\begin{equation}\label{eq:Weber number}
    We_\infty = \frac{\rho_\infty {U_\infty}^2 D}{\sigma},
\end{equation}
and, since the crossflow velocity decreases abruptly across the bow shock for jet injection into supersonic crossflow, the effective Weber number is based on the post-shock flow conditions downstream of the bow shock,
\begin{equation}\label{eq:Weber number effective}
    We_{eff} = \frac{\rho_{\infty2} {U^2_{\infty2}} D}{\sigma},
\end{equation}
along with the jet Reynolds number,
\begin{equation}\label{eq:Reynolds number of jet}
    Re_l = \frac{\rho_l U_l D}{\mu_l}.
\end{equation}
Finally, the normalized jet-to-jet separation distance, $s_x/D$, is varied from 5 to 18. Here, $\rho_\infty$, $U_\infty$ and $\rho_l$, $U_l$ denote the density and velocity of the crossflow and liquid jet, respectively, and the subscript $\infty2$ denotes flow conditions downstream of the bow shock. $T_\infty$, $\gamma$, and $R$ are the static crossflow temperature at the injection location, the specific heat ratio, and the gas constant, respectively, while $\sigma$ and $\mu_l$ are the surface tension and dynamic viscosity of water. The ranges of experimental parameters investigated are summarized in Table~\ref{tab: experimental parameters}.

\begin{table}
  \caption{Flow parameters and test cases considered in the present investigation.}
  \label{tab: experimental parameters}
  \renewcommand{\arraystretch}{1.5}
  \begin{ruledtabular}
  \begin{tabular}{lccccccc}
      Injector & $M_\infty$ & $s_x/D$ & $J$ & $U_\infty$ (m\,s$^{-1}$) & $U_l$ (m\,s$^{-1}$) & $Re_l$ ($\times 10^4$) & $We_\infty$ \\
      \hline
      Twin-jet & 2.5 & $5$--$18$ & $3.7$--$9.7$ & $585$ & $23.5$--$38$ & $1.84$--$2.98$ & $1446$ \\
      Single jet ($SJ$) & 2.5 & $0$ & $3.7$--$9.7$ & $585$ & $23.5$--$38$ & $2.64$--$4.26$ & $2066$ \\
  \end{tabular}
  \end{ruledtabular}
\end{table}

\subsection {Experimental methodology}
The liquid jet atomization process under supersonic crossflow conditions is a multiscale process, requiring different imaging systems at different spatial and temporal resolutions \citep{benYakar2002ultra}. Pulsed laser shadowgraphy was employed to visualize the near-field twin-jet interactions at high resolution, to evaluate the destabilization mechanism, jet breakup, and $UJ$--$DJ$ interactions. This technique used a fluorescent diffuser plate illuminated by a nanosecond pulsed laser (Litron, 200 mJ/pulse, 532 nm dual cavity Nd-YAG) at 15 Hz repetition rate, a microsecond-exposure CCD camera (Imager SX, $4.2$ Megapixel, $2360\times1776$), and a programmable timing unit for camera-laser synchronization. The near-field twin-jet interactions were imaged using a Macro Tokina 100 mm lens with a field of view of $31$ mm $\times$ $23$ mm ($44D\times33D$), giving a resolution of 76.8 pixel/mm, while twin-jet penetration height measurements used a 50 mm $f/1.8D$ Nikon lens with a larger field of view of $150$ mm $\times$ $113$ mm, focused on the central plane through the injected jet. The spanwise spray deformation was measured by PLMS in the frontal ($y$--$z$) view, with the laser sheet normal to the crossflow at $x=12D$ (Section~\ref{sec:droplet mechanisms}).

Twin-jet and $SJ$ droplet size and velocity measurements were obtained using the Particle/Droplet Image Analysis (PDIA) technique \citep{Medipati_Govardhan_Deivandran_Tropea_2025}, with an apparatus similar to the shadowgraphy setup except that the camera lens was replaced with a long-distance microscope (Questar QM-100) to resolve droplets as small as $5$-$7$ $\mu$m in diameter over a $1.8$ mm $\times$ $1.3$ mm field of view, at a pixel resolution of 1.3 pixels$/\mu$m. For each experimental condition, 500 droplet images were obtained in dual-frame mode with an inter-frame time of 0.8 $\mu$s at 15 Hz, and particle tracking velocimetry (PTV) was applied to the image pairs to estimate droplet velocities. Droplet velocity measurements reported by \citet{johnson&menon&mazumdar2023digital} using digital inline holography for a similar circular liquid jet configuration were found to agree well with PDIA-based measurements by \citet{medipati2023liquid}, supporting the present approach. Droplet images were recorded along the wall-normal direction at a far-downstream streamwise location, $x=60D_{eq}$.

The merit of PDIA lies in its direct imaging of droplets during atomization. It is a well-established technique, applied previously to air-assisted jets \citep{kashdan2004two,kourmatzis2015air} and liquid jets in subsonic crossflow \citep{sinha2015airblast,suryaprakash2018liquid}. \citet{Medipati_Govardhan_Deivandran_Tropea_2025} used the same technique for an elliptical liquid jet in supersonic crossflow and showed good agreement with phase Doppler particle analyzer (PDPA) measurements in a similar configuration \citep{linK.C_dropsize2004structures}. In the present study, the uncertainty in droplet size measurements is below 2 $\mu$m, determined from depth-of-field calibration images following the procedure described by \citet{sinha2015airblast}.

\section{Streamwise twin-jet interaction regimes}\label{sec:interaction regimes}

\begin{figure}
	\centering
	\includegraphics[width=0.85\textwidth]{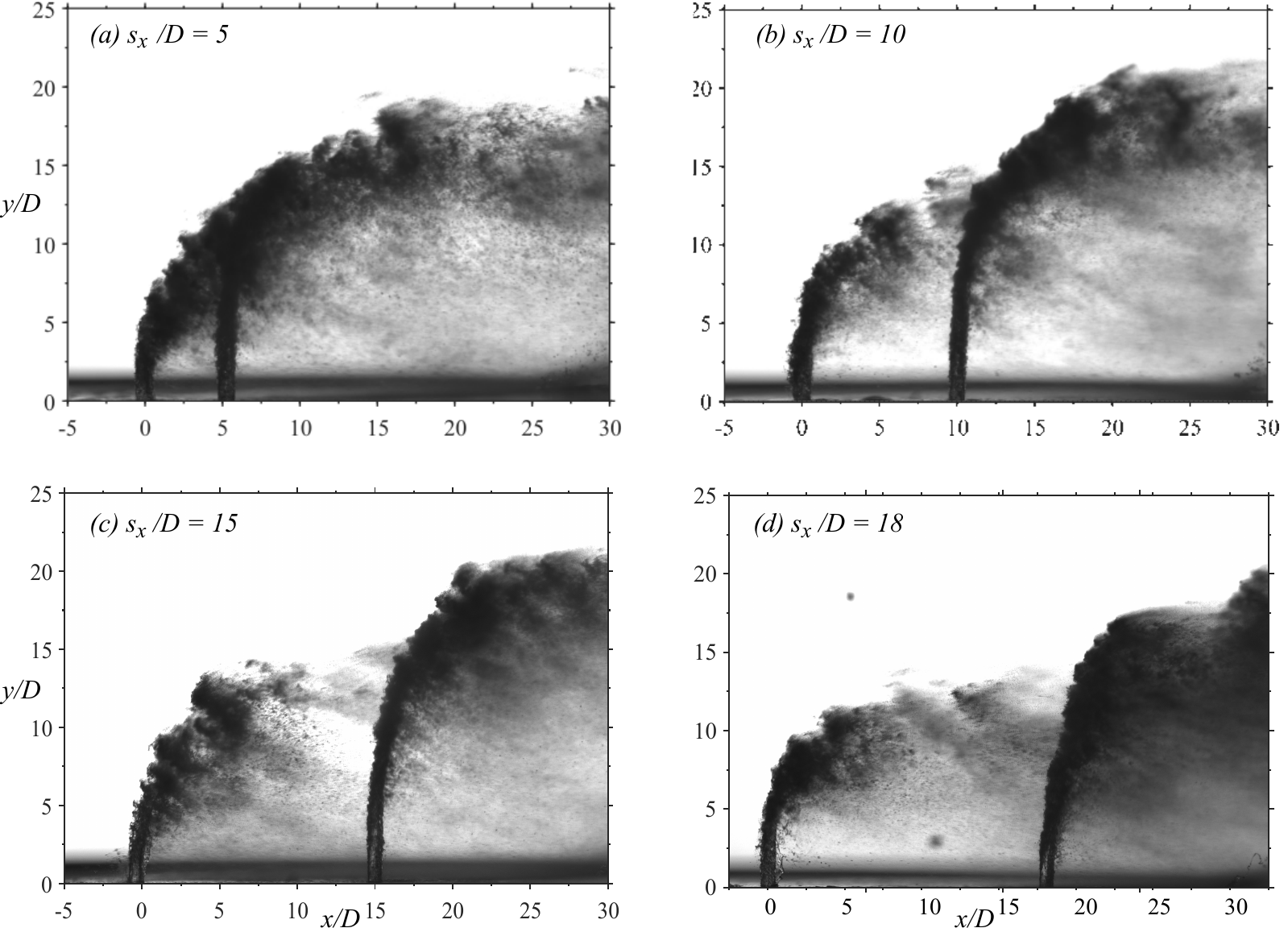}
	\caption{Instantaneous shadowgraph visualizations of upstream ($UJ$) and downstream ($DJ$) jet interactions for streamwise twin liquid jets in a $M_\infty=2.5$ supersonic crossflow at different jet spacings, $s_x/D$. The crossflow is from left to right.}
	\label{fig:Ch5.2_twin-jet regimes images}
\end{figure}

Instantaneous shadowgraph visualizations of twin liquid jets in a $M_\infty = 2.5$ crossflow (Fig.~\ref{fig:Ch5.2_twin-jet regimes images}) show that the streamwise jet spacing, $s_x/D$, strongly influences the jet interaction and the resulting spray development. The two identical jets interact through two coupled mechanisms: impingement, in which $UJ$ merges directly with $DJ$, and shielding, in which $UJ$ acts as a blockage that reduces the crossflow momentum imposed on $DJ$. Shielding allows $DJ$ to penetrate farther than $UJ$, and the extent of this penetration varies with $s_x/D$ as the relative contributions of shielding and impingement change.

\subsection{Twin-jet interactions: three regimes based on $s_x/D$}\label{section: shielding characteristics}

\begin{figure}
	\centering
	\includegraphics[width=0.95\textwidth]{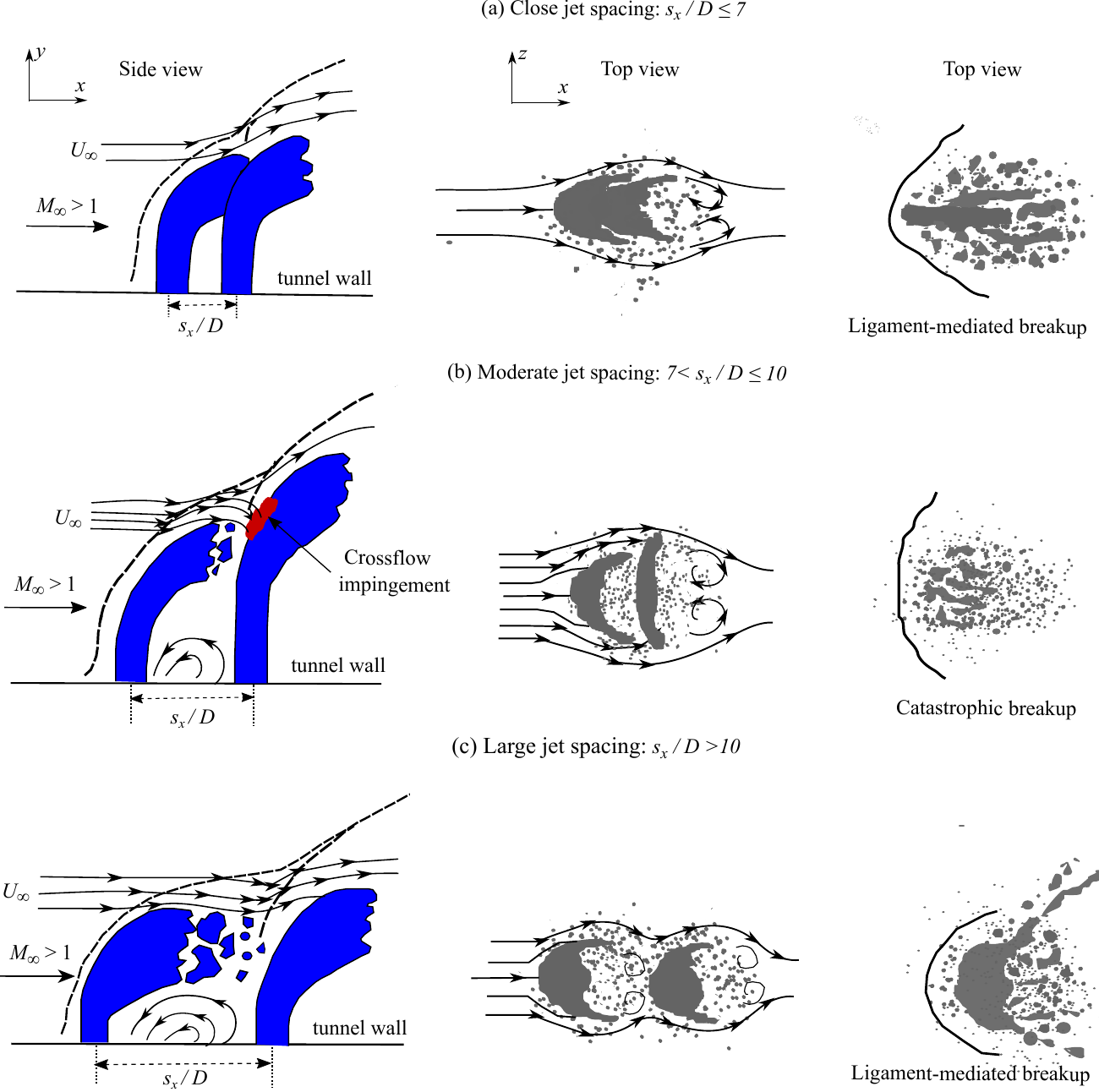}
	\caption{Schematic of the three streamwise twin-jet interaction regimes (left column): Regime 1, close jet spacing ($s_x/D \leq 7$), shielding with impingement; Regime 2, moderate jet spacing ($7 < s_x/D \leq 10$), shielding without impingement; Regime 3, large jet spacing ($s_x/D > 10$), limited shielding and no impingement. The middle and right columns show the corresponding fluid-element interaction and droplet formation mechanism. Droplets form through a progressive, ligament-mediated route at close and large spacings, and through catastrophic breakup at moderate spacing. The crossflow is from left to right; streamlines are drawn in the middle column, and the bow shock is omitted for clarity. The schematics are based on the present visualizations and droplet size measurements (Fig.~\ref{fig:Ch5.25_drop dia PDF compare}), and are further supported by observations of tandem jets in supersonic crossflow \citep[p.~12]{zhao2022numerical} and tandem liquid drops in high-speed crossflow \citep{wang2021experimental}.}
	\label{fig:fluid element slice}
\end{figure}

Three interaction regimes are identified from these visualizations: Regime 1, close jet spacing ($s_x/D \leq 7$), in which $UJ$ both shields and impinges on $DJ$; Regime 2, moderate jet spacing ($7 < s_x/D \leq 10$), in which $UJ$ shields $DJ$ without impinging on it; and Regime 3, large jet spacing ($s_x/D > 10$), with limited shielding and no impingement. These regimes are illustrated schematically in Fig.~\ref{fig:fluid element slice}, together with the corresponding jet breakup and droplet formation mechanisms examined in Section~\ref{instability waves}. The following sections show that the jet interactions differ substantially across the three regimes, leading to distinct atomization characteristics and droplet sizes downstream.

In Regime 1 ($s_x/D \leq 7$), $UJ$ merges with $DJ$ early in their development, so that the combined cross-section resembles a single streamwise-elongated jet rather than two distinct jets (Fig.~\ref{fig:fluid element slice}(a)). This early merging restricts the free ejection of $DJ$ into the crossflow and constrains its spray development.

In Regime 2 ($7 < s_x/D \leq 10$), $UJ$ breaks up just upstream of $DJ$, so that it no longer impinges on $DJ$ but still shields it effectively. Without impingement, and with a larger gap in which to develop, $DJ$ evolves more freely into the crossflow. It penetrates farther and exposes a larger part of its liquid column, particularly where its spray extends beyond the periphery of the $UJ$ spray, to the crossflow, which enhances its distortion and atomization. Liquid blobs from $UJ$ breakup, together with the recirculating downwash in the inter-jet region, also impinge intermittently on the windward surface of $DJ$. This downwash impingement is consistent with the flow field reported for unequal-height wall-mounted tandem cylinders by \citet{ouedraogo2023unsteady} and is depicted for the present configuration in Fig.~\ref{fig:fluid element slice}. These interactions spread $DJ$ in the spanwise direction into a liquid sheet oriented perpendicular to the crossflow. The sheet is then readily accelerated in the crossflow direction, which promotes the onset of RTI and leads to catastrophic breakup similar to that described by \citet{varga2003initial} for a coaxial jet, in which RTI develops on the accelerated crests of KHI waves, as discussed in Section~\ref{instability waves}. This interpretation is supported by the highest transverse (wall-normal) penetration and spanwise spread measured in this regime, and is confirmed by the droplet size measurements in Section~\ref{sec:drop size characteristics}. In several respects, this regime therefore represents an optimal spacing between the two jets.

In Regime 3 ($s_x/D > 10$), $UJ$ atomizes completely before reaching the $DJ$ injection location, so there is no impingement and only limited shielding. The loss of transverse momentum that accompanies the atomization of $UJ$ reduces its ability to shield $DJ$. As $s_x/D$ increases further, the two jets increasingly behave as independent single jets in crossflow, as reported for gaseous streamwise jets by \citet{pudsey2015behavior}. The following subsection shows how these variations in shielding and impingement affect jet penetration height, which in turn influences the breakup and atomization discussed in subsequent sections.

\subsection{Penetration height: Influence of $UJ$ shielding and $UJ$--$DJ$ interactions}

\begin{figure}
	\centering    
	\includegraphics[width=0.87\textwidth]{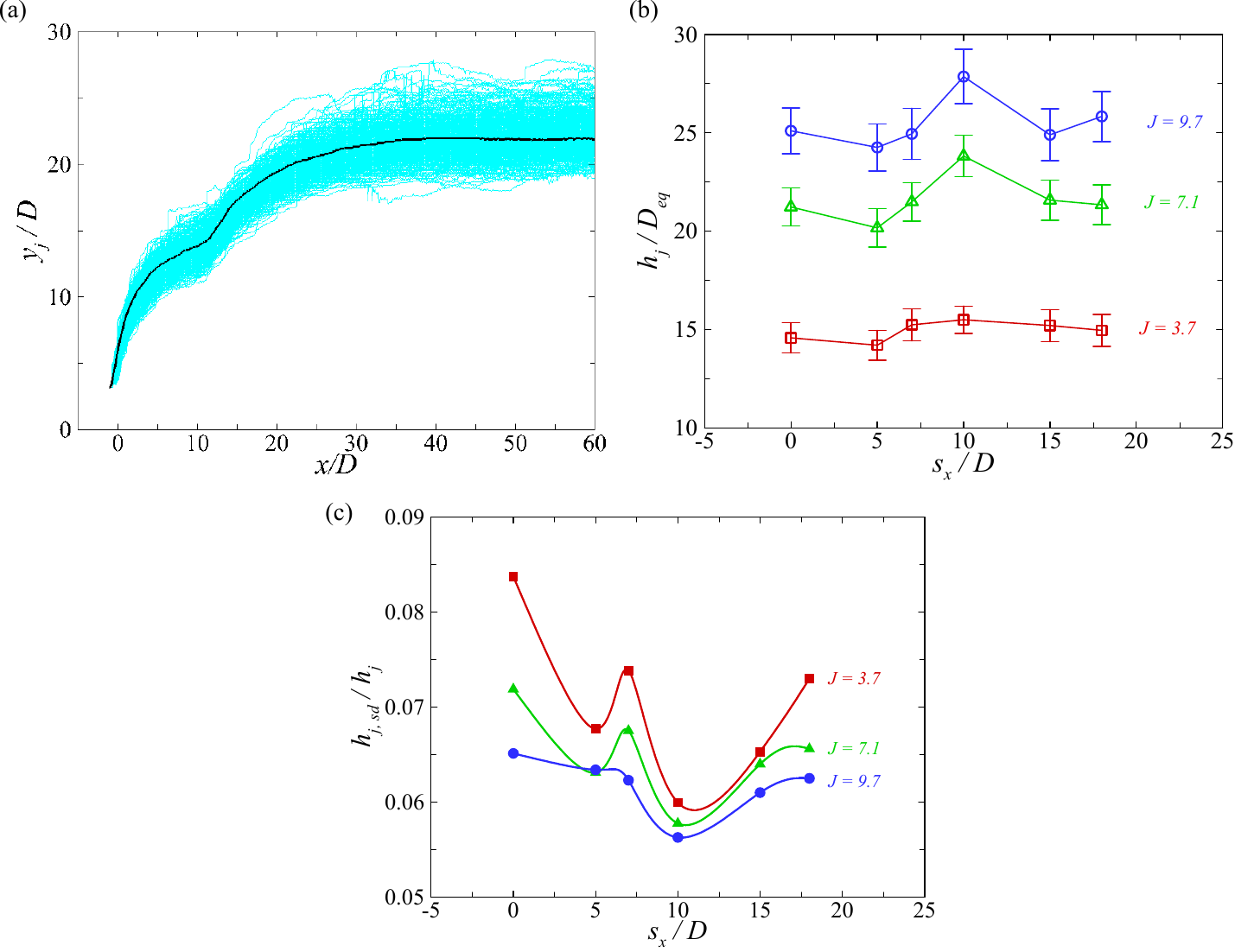}
	\caption{(a) Overlay of 500 instantaneous jet penetration height trajectories (cyan) highlighting the large unsteadiness in jet penetration height. The mean penetration height trajectory is shown by the black line. (b) The penetration height comparison across $s_x/D$ cases at different $J$ conditions, corresponding to a streamwise location of $x/D_{eq} = 45$ from the origin. (c) The variation in jet penetration height unsteadiness with $s_x/D$, compared at a streamwise distance of $x=20D_{eq}$ from the $UJ$ exit location for the respective $s_x/D$ cases.}
	\label{fig:Ch5.8_twin-jet mean hj in one frame}
\end{figure}

Variations in twin-jet interactions with $s_x/D$ directly influence the penetration height of the jets, particularly $DJ$, owing to the shielding and impingement variations discussed in Section~\ref{section: shielding characteristics}. Figure~\ref{fig:Ch5.8_twin-jet mean hj in one frame}(a) shows the substantial unsteadiness in the windward trajectory of the combined twin-jet spray, illustrated by 500 superposed instantaneous penetration trajectories (cyan) for a representative case with $s_x=10D$ at $J=3.7$. This unsteadiness likely arises from the combined effect of jet-jet interaction and the presence of high- and low-speed streaks in the turbulent crossflow boundary layer at the $UJ$ injection location \citep{ganapathisubramani2007effects,medipati2023liquid}, with low-speed streaks favoring higher penetration and high-speed streaks favoring lower penetration \citep{portz&segal2006penetration,pizzaia&Rossmann2018effect,medipati2023liquid}. The mean penetration trajectory ($h_j$) is obtained by averaging these 500 instantaneous trajectories (black line, Fig.~\ref{fig:Ch5.8_twin-jet mean hj in one frame}(a)). For comparison across $s_x/D$ and against the equivalent $SJ$ case, the jet origin is taken midway between the twin jets, coinciding with the $SJ$ injection location, and both vertical and horizontal distances are normalized by $D_{eq}=\sqrt{2}D$ for the twin-jet (diameter $D$) and single-jet (diameter $D_{eq}$) cases alike. With this normalization, the single-jet case corresponds to a twin-jet case with zero streamwise separation, $s_x/D=0$.

Figure~\ref{fig:Ch5.8_twin-jet mean hj in one frame}(b) presents the twin-jet mean penetration height against $s_x/D$, including $SJ$ ($s_x/D=0$), for different $J$ conditions at a nominal streamwise location of $x/D_{eq}=45$; the results are broadly insensitive to the exact choice of $x/D_{eq}$, since the penetration trends are smooth far downstream (Fig.~\ref{fig:Ch5.8_twin-jet mean hj in one frame}(a)). The highest penetration at any given $J$ occurs at $s_x/D=10$ (Regime 2), where shielding remains effective in the absence of impingement, reflecting the variations in $UJ$ shielding and jet-jet interaction discussed in Section~\ref{section: shielding characteristics}. As shown in Section~\ref{sec:drop size characteristics}, higher penetration enhances jet-crossflow interaction and, in turn, atomization.

The penetration unsteadiness ($h_{j,sd}$) of the twin-jet and $SJ$ cases is likewise obtained from the 500 instantaneous penetration heights at each streamwise location, and is compared in Fig.~\ref{fig:Ch5.8_twin-jet mean hj in one frame}(c) at a fixed streamwise location of $x=20D_{eq}$ across all $s_x/D$ cases. The lowest unsteadiness occurs at $s_x/D=10$ for all $J$ conditions studied, while unsteadiness is markedly higher in both Regime 1 ($s_x/D\leq7$) and Regime 3 ($s_x/D>10$). This lower unsteadiness in Regime 2 is likely related to its higher penetration height, which reduces the interaction of a larger portion of the jet with the high- and low-speed streaks within the crossflow turbulent boundary layer.

In summary, distributing the mass flow rate from a single jet into twin jets of equal total mass flow rate enhances spray performance, with twin-jet penetration consistently exceeding that of the $SJ$ case. The case $s_x/D=10$ (Regime 2) is identified as optimal, exhibiting both the highest penetration and the lowest penetration unsteadiness among all cases studied.

\section{Initial breakup of $UJ$ and $DJ$: Influence of $s_x/D$ on the breakup and droplet formation mechanism}\label{instability waves}

In this section, we first examine the influence of $s_x/D$ on the initial destabilization of the jets by measuring the instability wavelength ($\lambda$) near the injection location. We then discuss how $s_x/D$ affects the streamwise column breakup length ($x_b$) of $UJ$ and $DJ$ and their interaction away from the injection location, which together govern the droplet generation mechanism downstream.

\begin{figure}
    \centering
    \includegraphics[width=0.9\textwidth]{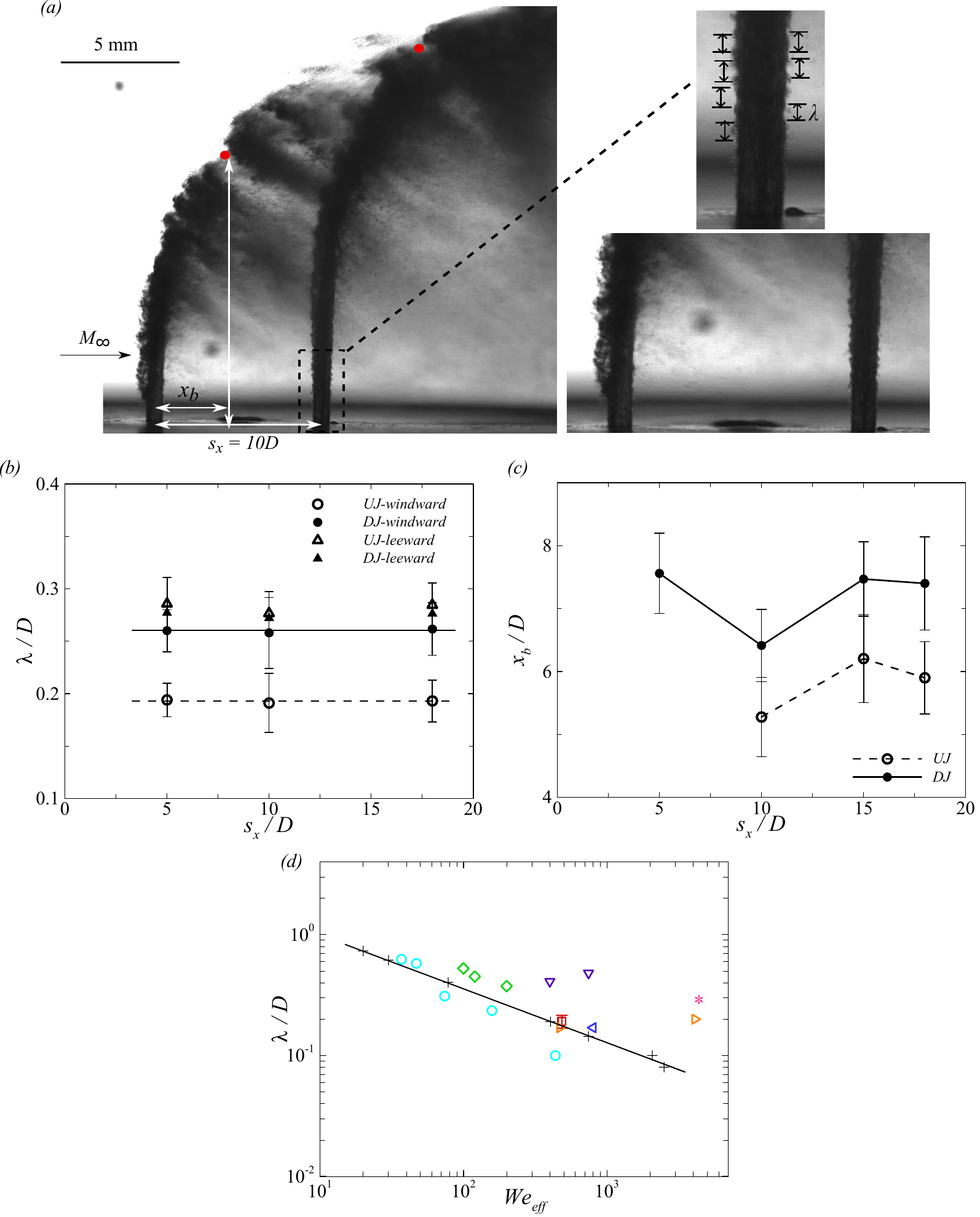}
    \caption{(a) Instantaneous visualization of the twin jets at $s_x/D = 10$ in a $M_\infty=2.5$ crossflow, showing the differences between the surface waves on the windward and leeward edges of $UJ$ and $DJ$. Zoomed-in views are shown in the insets on the right, with the top-right inset showing the waves on $DJ$. $\lambda$ is the instability wavelength, and $x_b$ is the instantaneous streamwise column breakup location (red dot). (b) Mean $\lambda$ and (c) mean $x_b$ of $UJ$ (open symbols) and $DJ$ (closed symbols) as functions of $s_x/D$. (d) Wavelength on the windward edge of $UJ$ due to RTI in the present study ($\color{red}\square$), compared with measurements for a single liquid jet in supersonic crossflow: $\color{violet}\nabla$, \citet{schetz1980wave}; $\color{green}\Diamond$, \citet{xiao2016large}; {\Large$\color{blue} \triangleleft$}, \citet{Medipati_Govardhan_Deivandran_Tropea_2025}; a single drop in supersonic crossflow: $\color{magenta}\ast$, \citet{joseph1999breakup}; {\Large$\color{orange}\triangleright$}, \citet{subhamsharma2021shock}; a single liquid jet in subsonic crossflow: {\color{black}--$\!$--}$\color{black}+${\color{black}--$\!$--}, \citet{mazallon1999primary}; and a small-diameter liquid jet in a coaxial high-speed gas stream: {\Large$\color{cyan}\circ$}, \citet{varga2003initial}.}
    \label{fig:breakup length}
\end{figure}

Figure~\ref{fig:breakup length}(a) shows the destabilization of $UJ$ and $DJ$ near their injection locations through the formation of surface waves (insets). Both jets subsequently break up at a streamwise distance $x_b$ from their respective injection centers (red dots), driven by the combined crossflow-jet and jet-jet interactions. The surface waves and breakup of $UJ$ are visibly more intense than those of $DJ$, whose windward and leeward surfaces are comparatively smooth and carry nearly identical waves (top-right inset).

This contrast reflects the different primary instabilities acting on the two jets at their injection locations. A liquid jet in crossflow is susceptible to both RTI and KHI, with their relative dominance set by the crossflow velocity relative to the jet velocity \citep{li&Soteriou2016high}. $UJ$ is directly exposed to the approaching supersonic crossflow, which imparts a large acceleration on its windward surface; its destabilization is therefore attributed to RTI \citep{schetz1977penetration,joseph1999breakup,xiao2016large}, with KHI playing only a weak role at the injection location. For $DJ$, the bow shock and shielding by $UJ$ reduce this crossflow acceleration and limit the role of RTI. $DJ$ instead destabilizes mainly through KHI, driven by its own injection velocity into the relatively quiescent recirculation zone behind $UJ$, in agreement with \citet{li&Soteriou2016high}. As shown by \citet{marmottant2004spray}, RTI dominates on a jet only when the crossflow time scale, $D/U_{\infty3}$ ($U_{\infty3}$ being the velocity at the $DJ$ injection location), is smaller than the transverse convection time scale of the injection-driven waves, $\lambda/U_l$. At the $DJ$ injection location, $D/U_{\infty3} > \lambda/U_l$ is expected, consistent with KHI rather than RTI. The near-identical wavelengths on the windward and leeward surfaces of $DJ$ further point to KHI as the common source of its waves. The leeward surface of $UJ$, similarly shielded from direct crossflow acceleration, shows the same KHI-driven wave character.

The instantaneous surface wavelengths of $UJ$ and $DJ$ were measured for different $s_x/D$ at $J=9.7$, and their means are shown in Fig.~\ref{fig:breakup length}(b). The windward wavelength of $UJ$ (dashed line) is consistently smaller than the wavelengths of $DJ$ (windward and leeward) and of the $UJ$ leeward surface (solid line). This is consistent with RTI producing shorter wavelengths than KHI under the present conditions, owing to the different velocity scales driving them ($U_\infty$ for RTI and $U_l$ for KHI). The windward and leeward wavelengths of $DJ$ are close to each other (closed circles and triangles), reinforcing the KHI interpretation.
Notably, $\lambda$ for both jets is essentially invariant with $s_x/D$, because the jets have not yet begun to interact at the injection location, where primary destabilization occurs and $\lambda$ is measured. Jet-jet interaction develops further downstream (Fig.~\ref{fig:Ch5.2_twin-jet regimes images}), where it governs breakup and droplet formation rather than initial destabilization.

The measured wavelengths of the RTI-driven $UJ$ windward surface and of the KHI-driven surfaces are compared with analytical estimates. The wavelength of maximum RTI growth rate under crossflow acceleration is \citep{joseph1999breakup,varga2003initial}
\begin{equation}\label{eq: RTI formula}
     \frac{\lambda}{D} = \frac{2\pi}{D} \sqrt{\frac{3\sigma}{\rho_l a}},
\end{equation}
where the crossflow acceleration $a$ is obtained from the drag force per unit height acting on the $UJ$ windward surface divided by the liquid mass per unit height:
\begin{equation}\label{eq: acceleration}
    a = \frac{0.5C_D\rho_{\infty2}U_{\infty2}^2}{\rho_l\frac{\pi D}{4}}.
\end{equation}
For KHI on $DJ$, driven by shear from the jet injection velocity and assuming negligible local crossflow velocity owing to $UJ$ shielding, the neutral (marginally stable) wavelength of a vortex sheet separating two inviscid fluids is \citep{chandrasekhar1961hydromagnetic}
\begin{equation}\label{eq: KHI formula}
     \frac{\lambda}{D} = \frac{2\pi}{D}\,\frac{(\rho_{\infty2}+\rho_l)\,\sigma}{\rho_{\infty2}\rho_l U_l^2}.
\end{equation}
This expression assumes zero vorticity thickness, which is reasonable here because the gas-liquid interface of $DJ$ forms abruptly at the injector exit within the recirculation region, unlike the gradually developing shear layer of a coaxial jet. Flow and fluid properties are taken from \citet{sathiyamoorthy2020penetration,fries&menon2021turbulent}, with $C_D=1.5$ in Eq.~\ref{eq: acceleration} based on measurements on a rigid circular cylinder at $M_\infty=2.5$ \citep{gowen1953drag}. Table~\ref{tab: wavelength comparison} compares the theoretical and measured wavelengths. The wavelengths are comparable for the three KHI cases, within about 12--22\%, whereas the RTI estimate for the $UJ$ windward surface over-predicts the measured wavelength by a factor of about 2.5. This discrepancy likely arises because $C_D$ is taken for a smooth rigid cylinder, whereas the drag on the deforming liquid jet, particularly with windward-surface deformation, is likely substantially higher; a higher drag would increase $a$ and reduce the predicted $\lambda$. Similarly large RTI discrepancies have been reported for drop and jet breakup in supersonic crossflow \citep{joseph1999breakup,subhamsharma2021shock,Medipati_Govardhan_Deivandran_Tropea_2025}.

The measured $\lambda/D$ on the $UJ$ windward surface ($\color{red}\square$) is also compared in Fig.~\ref{fig:breakup length}(d) with RTI-driven destabilization of drops and single jets in subsonic to supersonic crossflows. The good agreement indicates that the windward surface of $UJ$ destabilizes through the same RTI mechanism as $SJ$.

\begin{table}
  \caption{Comparison of measured and theoretical instability wavelengths for RTI and KHI.}
  \label{tab: wavelength comparison}
  \renewcommand{\arraystretch}{1.5}
  \begin{ruledtabular}
  \begin{tabular}{cccc}
       Surface & Instability mode & Experimental $\lambda/D$ & Theoretical $\lambda/D$ \\
       \hline
       $UJ$ windward & RTI & 0.193 & 0.5 \\
       $UJ$ leeward  & KHI & 0.285 & 0.32 \\
       $DJ$ windward & KHI & 0.263 & 0.32 \\
       $DJ$ leeward  & KHI & 0.274 & 0.32 \\
  \end{tabular}
  \end{ruledtabular}
\end{table}

Jet destabilization is confined to the injection location and is governed by the primary instabilities discussed above. The subsequent breakup and droplet formation, however, are strongly influenced by the crossflow-jet and $UJ$--$DJ$ interactions as the jets penetrate into the crossflow and bend along it. The level of crossflow-jet interaction depends strongly on $s_x/D$, particularly for $DJ$, whose shielding and impingement vary with $s_x/D$. The influence of $s_x/D$ on breakup is examined using the instantaneous breakup location (red dot in Fig.~\ref{fig:breakup length}(a)), defined, consistent with prior studies \citep{wu1997breakup,lee&&Sallam_turbulentjet2007primary,Medipati_Govardhan_Deivandran_Tropea_2025}, as the point at which jet fluid fully detaches from the bulk jet column. Figure~\ref{fig:breakup length}(c) shows the mean breakup length $x_b$ as a function of $s_x/D$ at $J=9.7$; $x_b/D$ for $UJ$ is not reported for $s_x/D \leq 7$, since $UJ$ merges with $DJ$ in these cases (Fig.~\ref{fig:Ch5.2_twin-jet regimes images}(a)).

\begin{figure}
    \centering
    \includegraphics[width=0.82\textwidth]{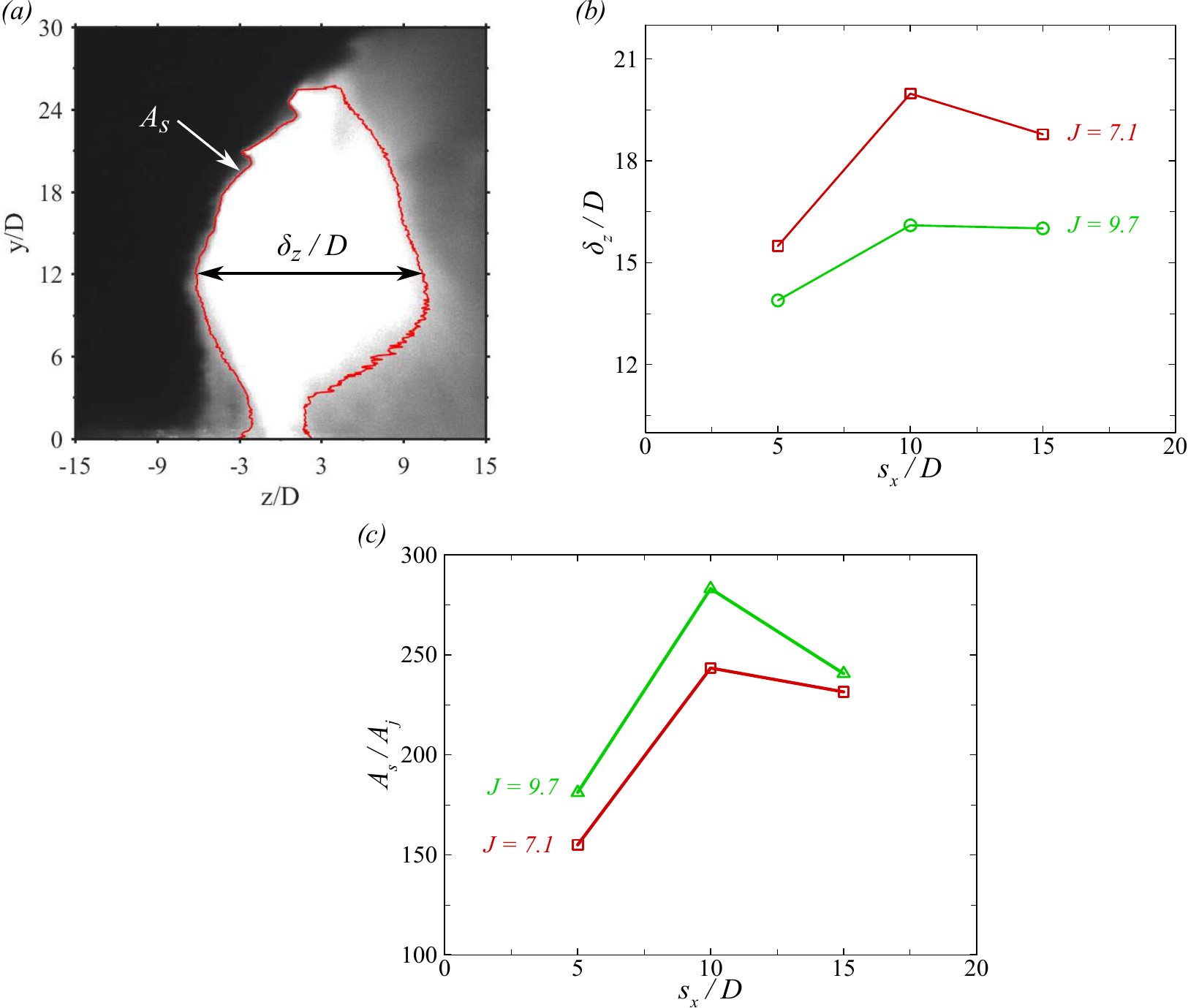}
    \caption{(a) Instantaneous frontal-view ($y$--$z$ plane) spray image for $s_x/D=10$ at $J=9.7$, acquired at $x/D=12$ from the center of the jet spacing, illustrating jet deformation and the spray plume area. The crossflow is directed out of the page. The instantaneous spanwise spray width ($\delta_z/D$), measured at $y\sim13D$, and the instantaneous spray plume area $A_s$ (enclosed by the red outer edge) are marked. Variation of (b) mean $\delta_z/D$ and (c) mean $A_s$ with $s_x/D$; $A_s$ is normalized by the combined injection area of the jets, $A_j$.}
    \label{fig:spray width}
\end{figure}

The breakup length of $UJ$ (open circles) is consistently shorter than that of $DJ$ (closed circles), since $UJ$ is directly exposed to the crossflow. The breakup time scale, $t^*=\frac{D}{U_{\infty2}}\sqrt{\rho_l/\rho_{\infty2}}$, depends on $U_{\infty2}$ and $\rho_{\infty2}$ at the respective injection locations \citep{hsiang1992near,Medipati_Govardhan_Deivandran_Tropea_2025}. Shielding by $UJ$ reduces the effective $U_{\infty2}$ acting on $DJ$, so $t^*$ is significantly higher for $DJ$ and its breakup is delayed relative to $UJ$ for all $s_x/D$. Among the spacings studied, however, $s_x/D=10$ gives the lowest $x_b/D$ for $DJ$, implying the shortest breakup time. Here, favorable jet-jet interaction allows $DJ$ to penetrate farther, exposing a larger fraction of its fluid to the higher crossflow velocity away from the wall, where the bow shock is more oblique and $U_{\infty2}$ is higher. The shorter breakup time means that $DJ$ deforms faster upstream of $x_b$, aided by direct crossflow interaction due to its higher penetration and by impingement of $UJ$ breakup fluid and downwash flow. Together, these drive stronger spanwise flattening of $DJ$ (Figs.~\ref{fig:fluid element slice} and \ref{fig:spray width}, discussed below). These features are largely absent at other spacings, owing to jet merging or limited shielding, and breakup is correspondingly delayed there. The lower $x_b/D$ at $s_x/D=10$ therefore implies earlier onset of secondary atomization, expected to produce the smallest droplets downstream (Section~\ref{sec:drop size characteristics}).

\subsection{Droplet production mechanisms: influence of $s_x/D$}\label{sec:droplet mechanisms}

As shown above, the primary destabilization of $UJ$ and $DJ$ at their injection locations is due to RTI and KHI, respectively, whereas droplet production is governed by a secondary instability mechanism that depends on $s_x/D$. We now consider how $s_x/D$ affects the $UJ$--$DJ$ interaction and droplet production downstream of the injection location, using the jet cross-sectional fluid slices in Fig.~\ref{fig:fluid element slice}.

In the close-spacing regime ($s_x/D\leq7$), the jets interact early and merge into a single thick, streamwise-elongated cross-section (Fig.~\ref{fig:fluid element slice}(a, middle)), consistent with observations for tandem droplets at small spacing \citep{kekesi2019interaction,wang2021experimental}. Droplets are generated by KHI shear stripping on the lateral edges of the merged jet and by acceleration-assisted RTI breakup of liquid clumps near the column breakup location (Fig.~\ref{fig:Ch5.2_twin-jet regimes images}(a)). The large clumps carry most of the injected liquid and break up progressively from their edges toward the core through multiscale breakup events \citep{rao2026secondary}, producing larger droplets. Droplet production is therefore dominated by this acceleration-driven, ligament-mediated breakup of clumps (Fig.~\ref{fig:fluid element slice}(a, right)). In the large-spacing regime ($s_x/D>10$), shielding is reduced, jet-jet interaction is minimal, and each jet deforms nearly independently, as an isolated single jet would (Fig.~\ref{fig:fluid element slice}(c, middle)). Droplets again result from KHI shear stripping on the lateral edges and acceleration-driven breakup of liquid clumps beyond the column breakup location (Figs.~\ref{fig:Ch5.2_twin-jet regimes images}(c) and (d)). In both regimes, the merged jets at close spacing and the non-interacting jets at large spacing resemble $SJ$, and droplet production follows the single-jet breakup described by \citet{xiao2016large}.

At moderate spacing ($7<s_x/D\leq10$), the fluid element of $DJ$ flattens spanwise into a thin sheet (Fig.~\ref{fig:fluid element slice}(b, middle)) owing to stronger crossflow-jet interaction (shorter $x_b$ and $t^*$), which results from its higher penetration (Fig.~\ref{fig:Ch5.8_twin-jet mean hj in one frame}(b)) and flow impingement. This spanwise flattening favors the onset of RTI on the thin sheet, promoting catastrophic, impact-stripping breakup of $DJ$ through direct RTI (Fig.~\ref{fig:Ch5.2_twin-jet regimes images}(b)); shear stripping of $DJ$ is minimal owing to effective shielding. This RTI-dominated droplet generation resembles that described by \citet{varga2003initial} for a small-diameter liquid jet in a coaxial high-speed gas stream, where KHI waves form on the jet surface (primary instability) and RTI develops on the accelerated wave crests, breaking them up into droplets (secondary instability). It is also consistent with the $DJ$ breakup observed by \citet{zhao2022numerical}, who emphasized that direct exposure to the high-speed crossflow and jet flattening promote droplet generation by RTI. KHI shear stripping of $UJ$ is also expected to be minor in this regime, since the emerging $DJ$ interrupts sustained KHI development on $UJ$ before droplets form.

The secondary instability governing droplet generation therefore varies with $s_x/D$. At close and large spacings, droplets form through combined KHI and dominant RTI acting via the ligament-mediated route, whereas at moderate spacing $DJ$ undergoes catastrophic breakup through direct RTI, assisted by its higher penetration and spanwise flattening (Fig.~\ref{fig:fluid element slice}). This catastrophic breakup is expected to yield smaller droplets at moderate spacing than at the other spacings, as shown and discussed in the next section.

In addition to the highest penetration at moderate spacing noted earlier, quantitative support for this droplet generation picture comes from measurements of the combined spanwise spray width ($\delta_z/D$) and spray plume area ($A_s/A_j$). A low $\delta_z/D$ indicates little spanwise deformation and a thick streamwise liquid core, whereas a high $\delta_z/D$ indicates a thin liquid sheet facing the crossflow. $\delta_z/D$ was measured by PLMS in the frontal view, with the laser sheet normal to the crossflow at $x=12D$ from the twin-jet injection center. A sample instantaneous image for $s_x/D=10$ is shown in Fig.~\ref{fig:spray width}(a) with the spray contour; the marked $\delta_z/D$ is the instantaneous maximum spray width near $y\sim13D$ (spray core), reflecting jet flattening through interaction with the flow field. Mean $\delta_z/D$ and $A_s/A_j$ at two $J$ values
 are shown in Figs.~\ref{fig:spray width}(b) and (c). The highest $\delta_z/D$ occurs at $s_x/D=10$ for both $J$ values, consistent with the large spanwise deformation in Fig.~\ref{fig:fluid element slice}(b). The highest $A_s/A_j$ also occurs at $s_x/D=10$, reflecting the combined effect of large spanwise spray width and increased $DJ$ penetration from improved shielding (Fig.~\ref{fig:Ch5.2_twin-jet regimes images}(b)). Taken together, Figs.~\ref{fig:fluid element slice}, \ref{fig:breakup length}, and \ref{fig:spray width} indicate that the moderate-spacing regime has the most favorable breakup characteristics: its shorter streamwise breakup length corresponds to earlier onset of catastrophic breakup through direct RTI, which is expected to produce the smallest droplets downstream, as discussed in the next section (Section~\ref{sec:drop size characteristics}).

\section{Spray droplet size characteristics: Role of jet spacing}\label{sec:drop size characteristics}

Building on the $s_x/D$-dependent jet-jet interactions and near-field breakup characteristics discussed in the previous sections, this section presents the droplet size distributions measured further downstream as a function of $s_x/D$, and relates them to the variation with $s_x/D$ of the secondary instability mechanisms (RTI and KHI) governing droplet generation.

\begin{figure}
	\centering
	\includegraphics[width=0.66\textwidth]{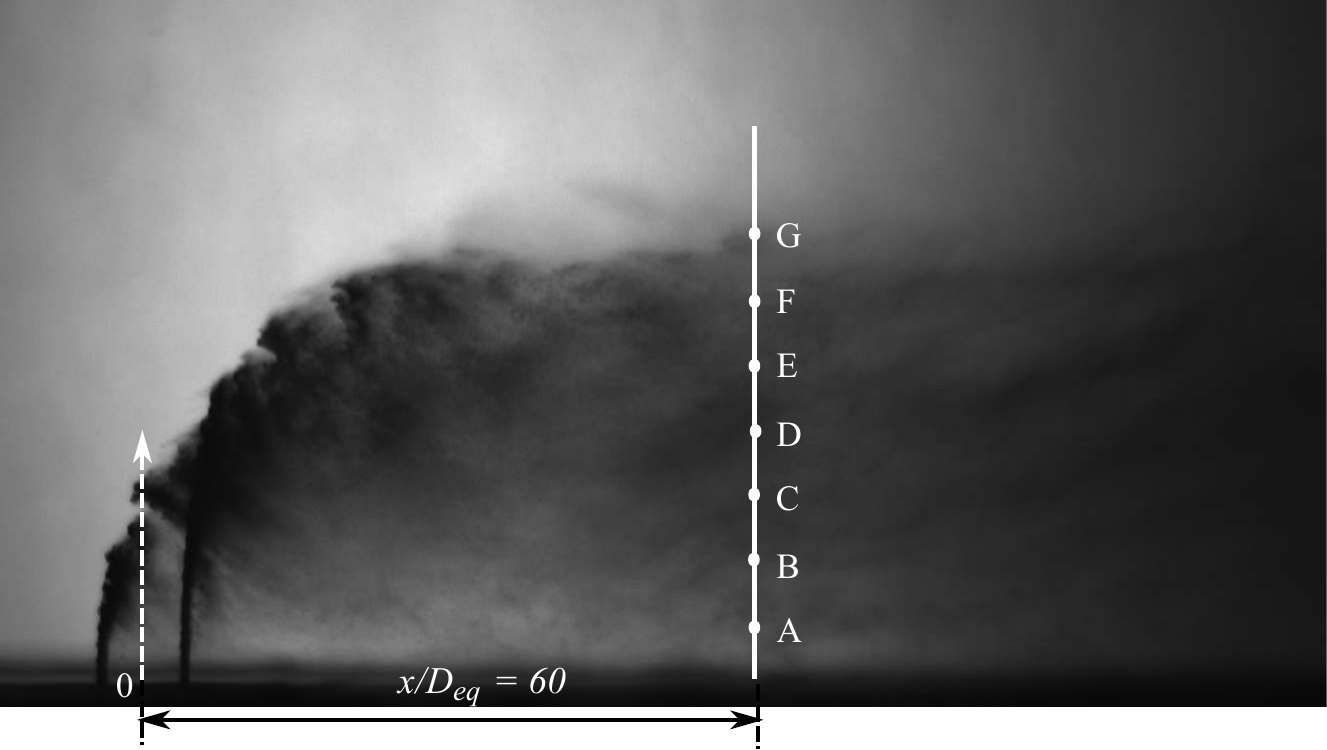}
	\caption{Instantaneous twin-jet spray image with the transverse ($y$) measurement locations A to G marked. All locations are at $x=60D_{eq}$ from the midpoint between the two jets.}
	\label{fig:Ch5.23_twin-jet drop images}
\end{figure}

\subsection{Droplet size and volume distributions}

\begin{figure}
    \centering
    \includegraphics[width=0.91\textwidth]{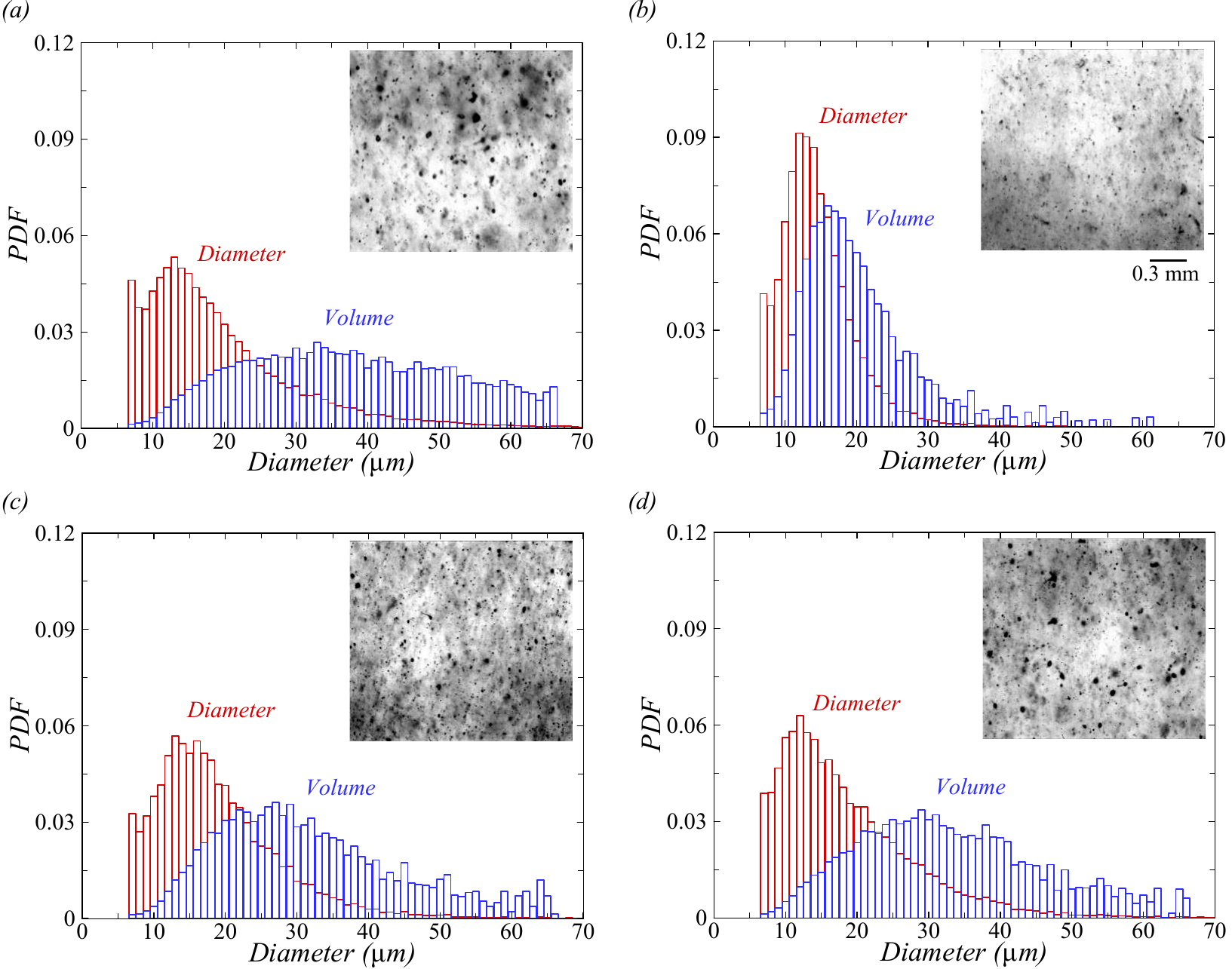}
    \caption{Number-based droplet size PDF (red) and droplet volume PDF (blue) for (a) $s_x/D=5$, (b) $s_x/D=10$, (c) $s_x/D=15$ and (d) $SJ$ at transverse location D ($y/h_d=0.57$), $x=60D_{eq}$ and $J = 9.7$. Insets show sample instantaneous droplet images; the scale bar is shown in (b).}
    \label{fig:Ch5.24_drop dia and volume PDF}
\end{figure}

Droplet sizes were measured with PDIA at $x=60D_{eq}$ from the origin, midway between the $UJ$ and $DJ$ injection locations, at transverse locations from near the wall to the spray edge (A to G, Fig.~\ref{fig:Ch5.23_twin-jet drop images}). The measurement locations are spaced $5D_{eq}$ apart, and all data correspond to $J = 9.7$. The insets of Fig.~\ref{fig:Ch5.24_drop dia and volume PDF} show sample instantaneous droplet images, acquired over a 1.8 mm $\times$ 1.3 mm field of view, at the spray-core location D ($y=20D_{eq}$; the location label is not to be confused with the jet diameter $D$) for the twin-jet cases and $SJ$. The dark spots in these images are droplets.

These images already show a qualitative difference: the $s_x/D = 10$ case produces visibly smaller droplets than the other twin-jet spacings and $SJ$ ($s_x/D = 0$). This is consistent with the combined effects discussed previously, namely effective $UJ$--$DJ$ shielding, a lower $x_b/D$ marking earlier onset of secondary atomization, and greater spanwise flattening ($\delta_z/D$) enhancing the interaction of $DJ$ with the crossflow, which together promote catastrophic, RTI-driven droplet generation.

To quantify this, 500 high-resolution droplet images were recorded for each case at each transverse location. Number and volume distributions are presented near the tunnel wall (location B), in the spray core (locations C and D) and at the spray edge (location G), together giving an overview of the full spray. The spray edge, and hence the local maximum droplet penetration height ($h_d$), is defined as the location where fewer than 10 droplets on average appear per instantaneous image \citep{Medipati_Govardhan_Deivandran_Tropea_2025}; transverse locations are normalized by $h_d$ throughout.

Figure~\ref{fig:Ch5.24_drop dia and volume PDF} shows the droplet size (red) and volume (blue) distributions at location D. The size distribution peaks near 13 $\mu$m in all cases, but its spread depends strongly on $s_x/D$: the $s_x/D = 10$ case gives a much narrower range of diameters, with an upper bound below 35 $\mu$m (Fig.~\ref{fig:Ch5.24_drop dia and volume PDF}(b)), than the other spacings and $SJ$. The volume distribution, which shows how the injected liquid volume is distributed across droplet sizes, is similarly narrower for $s_x/D=10$, and its peak (17 $\mu$m) lies close to that of the size distribution (13 $\mu$m). In all other cases, the volume distribution peaks at 30--35 $\mu$m, well above the size-distribution peak, indicating that most of the injected liquid resides in relatively large droplets. Atomization at $s_x/D=10$ is therefore distinct and catastrophic, converting most of the liquid volume into fine droplets, with the volume distribution peaking near 17 $\mu$m. For the remaining spacings and $SJ$, the volume distributions are skewed toward large droplets, consistent with progressive breakup through combined KHI and dominant RTI, as discussed in Section~\ref{sec:droplet mechanisms}.

\begin{figure}
	\centering
	\includegraphics[width=0.91\textwidth]{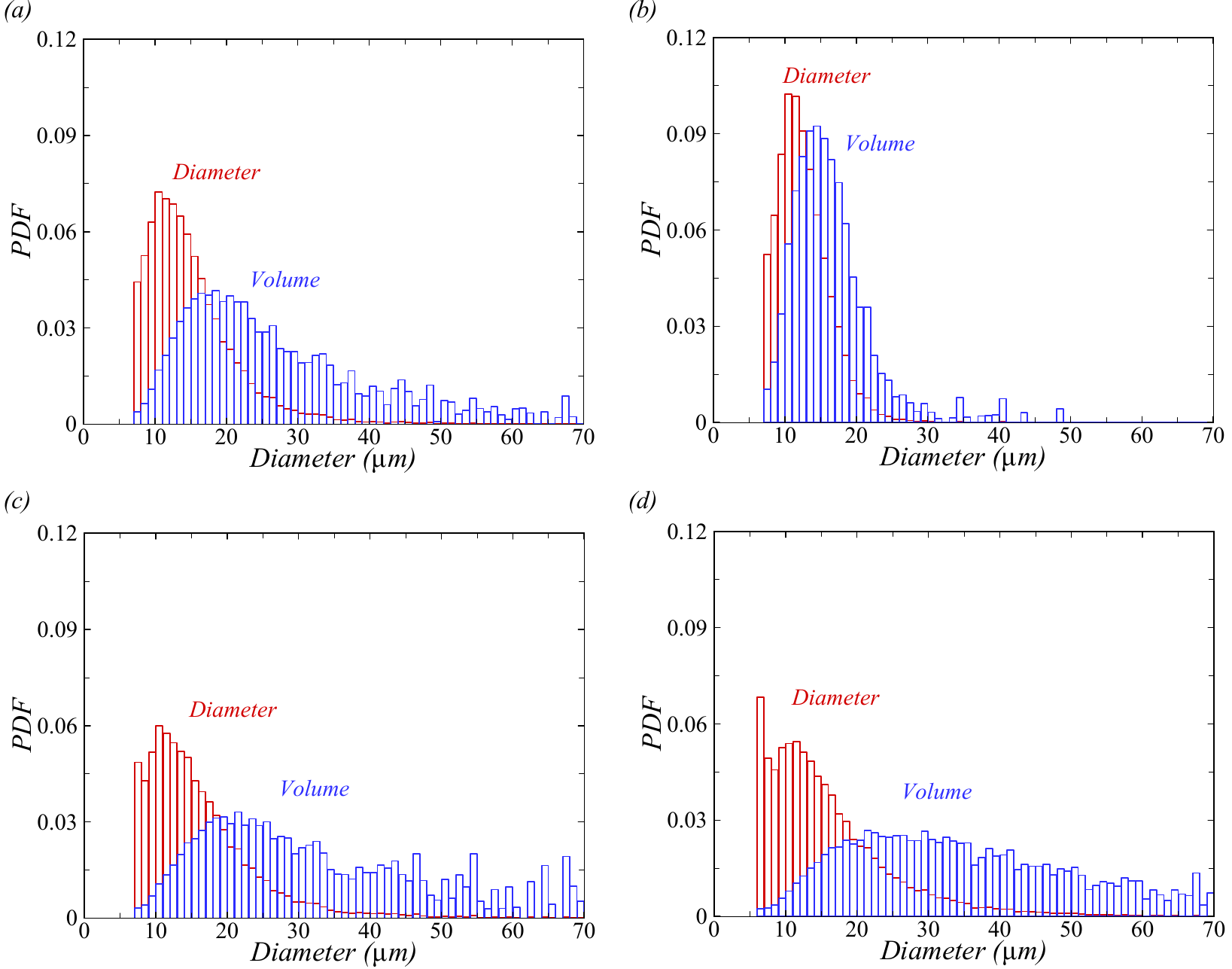}
	\caption{Droplet size (red) and volume (blue) PDFs for (a) $s_x/D=5$, (b) $s_x/D=10$, (c) $s_x/D=15$ and (d) $SJ$ at transverse location C ($y/h_d=0.42$)
, $x=60D_{eq}$ and $J = 9.7$. The origin is shown in Fig.~\ref{fig:Ch5.23_twin-jet drop images}.}
	\label{fig:drop PDF yd20}
\end{figure}

\begin{figure}
    \centering
    \includegraphics[width=0.93\textwidth]{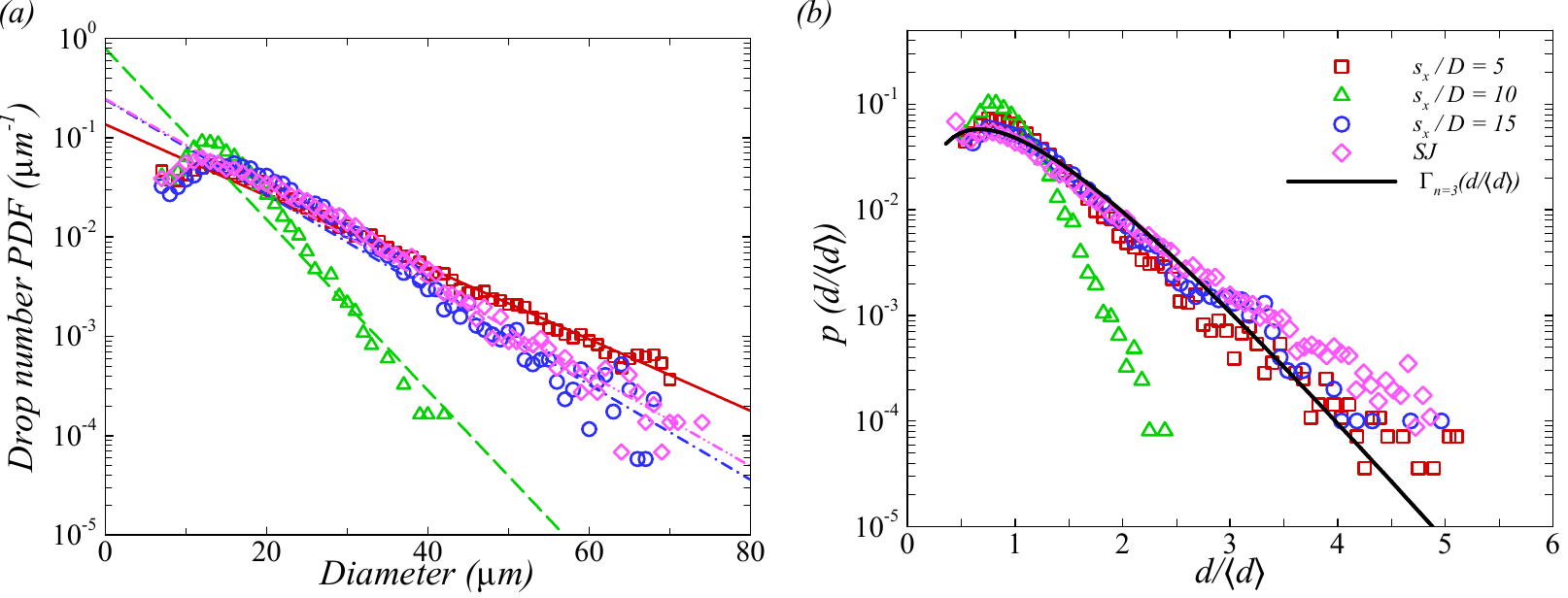}
    \caption{Droplet size PDFs (semi-log scale) for the twin-jet and $SJ$ cases at spray-core locations (a) C ($y/h_d=0.43$) and (b) D ($y/h_d=0.57$), at $x=60D_{eq}$ and $J = 9.7$. The solid black line in (b) is the gamma distribution (Eq.~\ref{eq:gamma distribution}) with $n=3$ and $\langle d\rangle=14$ $\mu$m. $\color{red}\square$ {\color{red}---$\!$---}, $s_x/D=5$; $\color{green}\Delta$ $\color{green}---$, $s_x/D=10$; {\Large $\color{blue}\circ$} $\color{blue}-\cdot-$, $s_x/D=15$; $\color{magenta}\Diamond$ $\color{magenta}-\cdot\cdot-$, $SJ$.}
    \label{fig:Ch5.25_drop dia PDF compare}
\end{figure}

The size and volume PDFs at location C ($y=15D_{eq}$, near the spray core; Fig.~\ref{fig:drop PDF yd20}) show the same trend. To examine the large-diameter tail, Fig.~\ref{fig:Ch5.25_drop dia PDF compare}(a) compares the size PDFs at location C on a semi-log scale, highlighting the exponential fall-off of large droplets, $p(d)\sim e^{-\xi d}$. The fall-off is fastest for $s_x/D=10$ ($\xi\approx0.2$ $\mu$m$^{-1}$) and slower for the other cases ($\xi\approx0.08$ $\mu$m$^{-1}$), consistent with catastrophic breakup suppressing the largest droplets at moderate spacing. For the other cases, in which large droplets are produced by progressive, multiscale, ligament-mediated breakup, the size distribution is expected to follow a gamma distribution \citep{villermaux2007fragmentation,rao2026secondary},
\begin{equation}\label{eq:gamma distribution}
p(d/\langle d\rangle)=
 \frac{n^n}{\Gamma(n)} \, \left( \frac{d}{\langle d\rangle} \right) ^{n-1} \, e^{-n \, (d/\langle d\rangle)},
\end{equation}
where $d$ is the droplet size, $\langle d\rangle$ the mean droplet size, $n$ the distribution parameter and $\Gamma(n)$ the gamma function. Catastrophic breakup at $s_x/D=10$ is expected to deviate from this form. Figure~\ref{fig:Ch5.25_drop dia PDF compare}(b) tests this at location D against Eq.~\ref{eq:gamma distribution} with $n=3$ and $\langle d\rangle=14$ $\mu$m.

Figure~\ref{fig:Ch5.25_drop dia PDF compare}(b) shows a clear split between the cases. The close ($s_x/D=5$) and large ($s_x/D=15$) spacings and $SJ$ agree closely with the gamma distribution, as expected for droplets produced by progressive, ligament-mediated breakup through combined KHI shear stripping and dominant acceleration-driven RTI. This common agreement reflects a shared breakup mechanism, since the merged jets at close spacing and the non-interacting jets at large spacing both behave as $SJ$. The moderate spacing ($s_x/D=10$), in contrast, departs markedly from the gamma distribution, with a narrower distribution and a much faster decay of the large-droplet tail ($\xi\approx0.2$ versus $0.08$ $\mu$m$^{-1}$; Fig.~\ref{fig:Ch5.25_drop dia PDF compare}(a)). This departure is a central result of the present study. Because the gamma distribution arises from the fragmentation of ligaments, a size distribution that does not follow it indicates that droplets at moderate spacing are not produced through the ligament-mediated route. They form instead through rapid, catastrophic breakup by direct RTI, which bypasses ligament formation (Fig.~\ref{fig:fluid element slice}).

\begin{figure}
    \centering
    \includegraphics[width=0.92\textwidth]{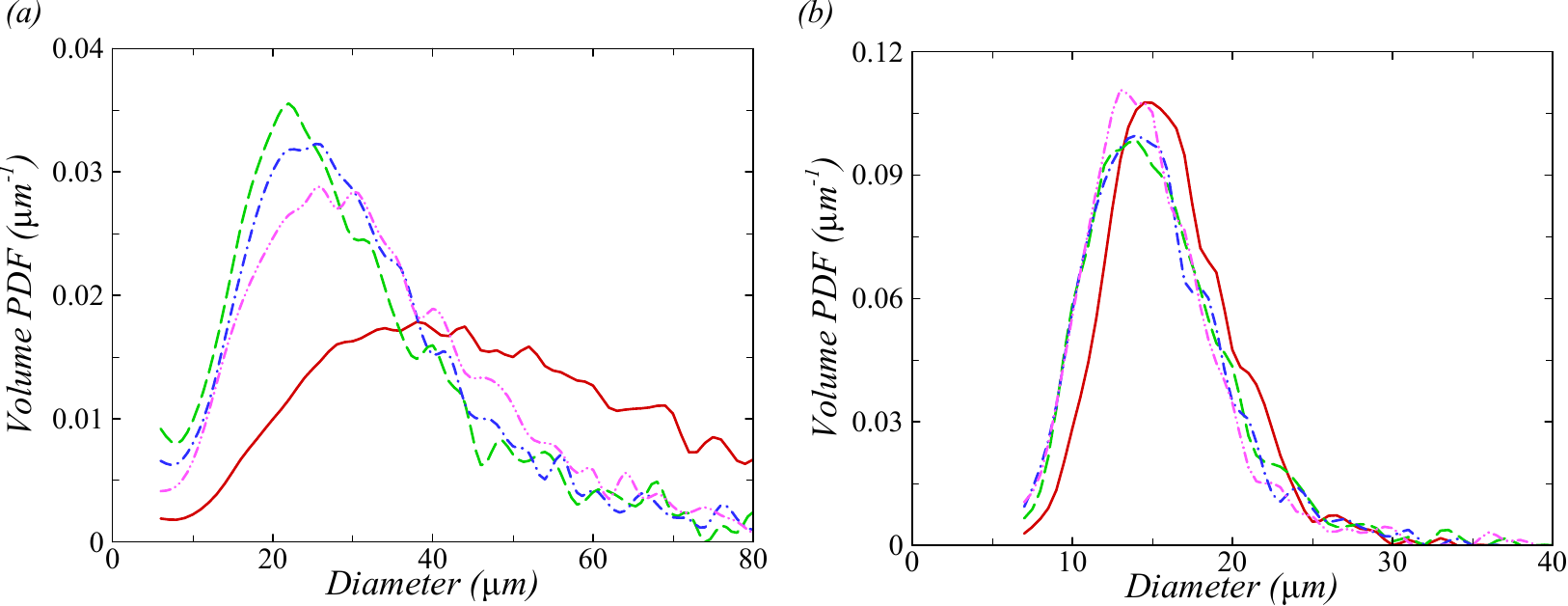}
    \caption{Droplet volume PDFs for the twin-jet and $SJ$ cases (a) near the tunnel wall, B ($y/h_d=0.29$), and (b) at the spray edge, G ($y/h_d=1$), at $x=60D_{eq}$ and $J = 9.7$. {\color{red}---$\!$---}, $s_x/D=5$; $\color{green}---$, $s_x/D=10$; $\color{blue}-\cdot-$, $s_x/D=15$; $\color{magenta}-\cdot\cdot-$, $SJ$.}
    \label{fig:Ch5.25_drop dia PDF compare_1}
\end{figure}

Away from the spray core, the volume PDFs (Fig.~\ref{fig:Ch5.25_drop dia PDF compare_1}) show the same trend in weaker form near the wall (location B), with $s_x/D=10$ again giving the narrowest distribution and $s_x/D=5$ shifted to larger diameters. At the spray edge (location G), the distributions are essentially indistinguishable across all cases, since the spray edge interacts directly with the supersonic crossflow regardless of $s_x/D$.

Overall, $s_x/D = 10$ produces much narrower droplet size and volume distributions than all other cases and is the only case whose size distribution departs from the gamma form, owing to catastrophic breakup through direct RTI enabled by the near-field $UJ$--$DJ$ interactions. Splitting the mass flow rate of a single jet between two jets therefore benefits atomization only near this optimal spacing, where it clearly outperforms the equivalent $SJ$ ($s_x/D=0$).

\subsection{Droplet SMD and velocity}

\begin{figure}
    \centering
    \includegraphics[width=0.94\textwidth]{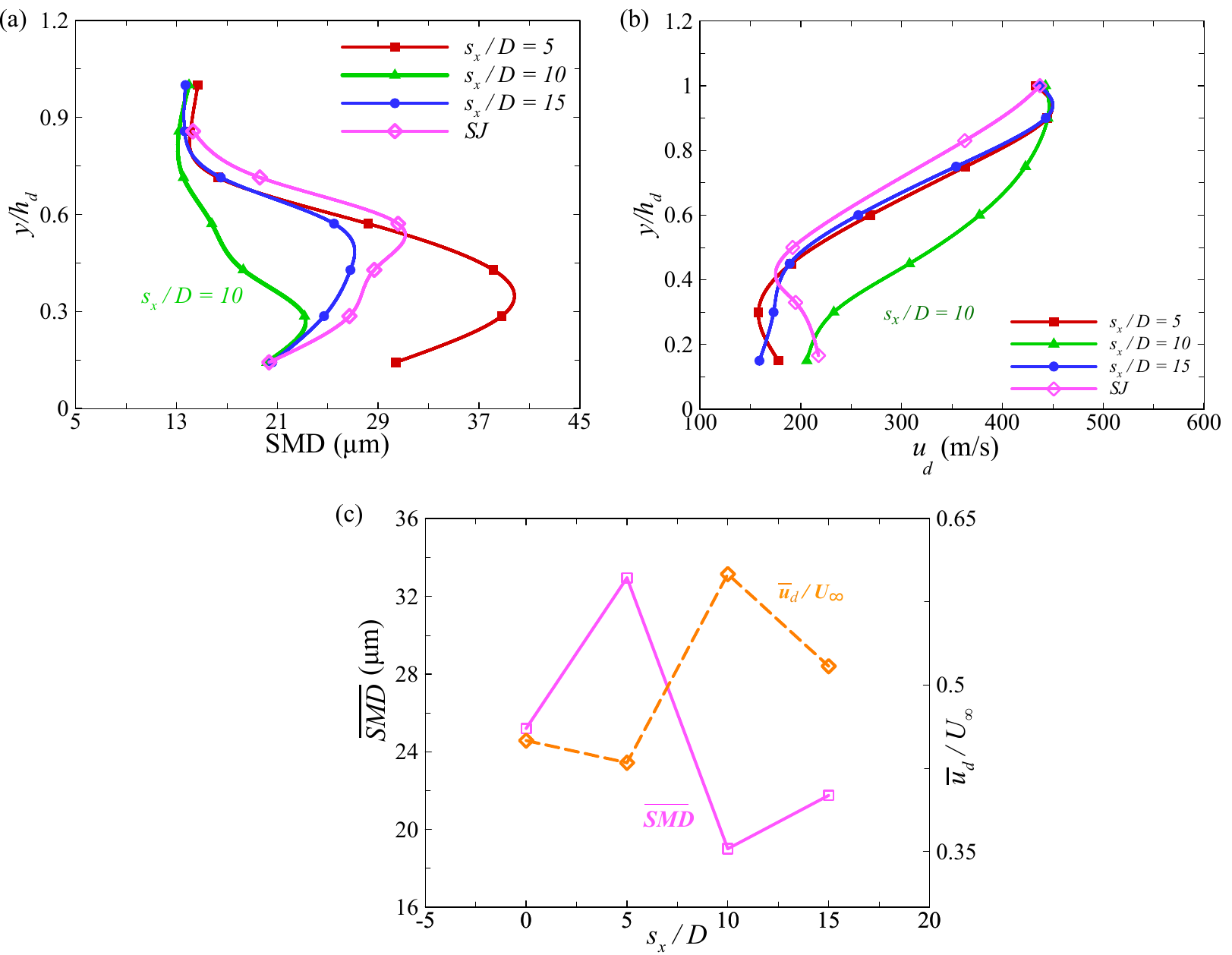}
    \caption{Droplet (a) SMD and (b) streamwise velocity across the spray for the twin-jet and $SJ$ cases at $x=60D_{eq}$ and $J = 9.7$. (c) Spray-averaged $\overline{SMD}$ (solid line) and droplet velocity $\overline{u_d}$ (dashed line) as functions of $s_x/D$, computed from all droplets at locations A to G.}
    \label{fig:Ch5.29_drop SMD}
\end{figure}

The Sauter mean diameter (SMD), the diameter of a droplet with the same volume-to-surface-area ratio as the whole distribution, is defined as
\begin{equation}\label{eq:SMD equation}
	\text{SMD} = \frac{\sum_{i=1}^m n_i d_i^3}{\sum_{i=1}^m n_i d_i^2},
\end{equation}
where $m$ is the number of droplet size classes, $n_i$ the droplet count in class $i$, and $d_i$ the corresponding diameter. Figure~\ref{fig:Ch5.29_drop SMD}(a) shows the SMD across the spray. In the spray core (locations C to E), the moderate spacing ($s_x/D=10$) gives the lowest SMD, reflecting its larger population of small droplets, while the close ($s_x/D=5$) and large ($s_x/D=15$) spacings and $SJ$ give higher values, in line with the progressive ligament-mediated breakup in Fig.~\ref{fig:fluid element slice}. Near the wall and at the spray edge, the differences between cases are negligible, except for a higher SMD near the wall at $s_x/D=5$. For the close and large spacings and $SJ$, the SMD profile across the spray is S-shaped, with the largest droplets at the core, matching earlier observations for single liquid jets in supersonic crossflow \citep{linK.C_dropsize2004structures,medipati2023liquid}. The $s_x/D=10$ profile instead has a pronounced minimum at the core, where distributing the $SJ$ flow rate between two jets at the optimal spacing improves atomization most. The droplet streamwise velocity ($u_d$; Fig.~\ref{fig:Ch5.29_drop SMD}(b)) is also highest for $s_x/D=10$, since its smaller droplets have lower inertia and are accelerated more rapidly by the crossflow.

Figure~\ref{fig:Ch5.29_drop SMD}(c) shows the spray-averaged $\overline{SMD}$ and $\overline{u_d}$ (locations A to G) as functions of $s_x/D$. The lowest $\overline{SMD}$ and highest $\overline{u_d}$ occur near $s_x/D=10$, confirming an optimal spacing there, and $\overline{SMD}$ for $SJ$ is much higher than at this spacing.

For a small-diameter liquid jet in a coaxial high-speed gas stream, where RTI develops on the accelerated crests of KHI waves, \citet{varga2003initial} reported $\overline{SMD}\approx0.18$--$0.20\lambda$, where $\lambda$ is the RTI wavelength; the ratio varies with streamwise location, since $\overline{SMD}$ decreases with $x/D$. At $s_x/D=10$, the present measurements for the twin liquid jet in crossflow give $\overline{SMD}\approx0.14\lambda\approx19.1$ $\mu$m, the $\lambda$ here corresponding to the measured RTI wavelength on the windward side of the $UJ$.

In summary, $s_x/D=10$ produces the smallest droplets and the narrowest size distribution of all cases, through RTI-driven catastrophic breakup enabled by the near-field jet interactions. At close spacing ($s_x/D=5$), jet merging limits the interaction of the jet fluid with the crossflow, and droplets form through ligament-mediated breakup by combined KHI shear stripping and dominant acceleration-driven RTI, giving larger droplets. At large spacing ($s_x/D=15$), each jet atomizes nearly independently, through the same mechanism as $SJ$ and the close-spacing case. The droplet size PDFs support this picture: these cases follow the gamma distribution characteristic of ligament-mediated breakup, whereas the moderate spacing departs from it, as expected for catastrophic breakup that bypasses that route. Splitting the $SJ$ mass flow rate between twin jets therefore improves atomization, in terms of droplet size and SMD, only near the optimal spacing.

\section{Summary and Conclusions}\label{sec:conclusion}

\begin{figure}
	\centering
	\includegraphics[width=0.91\textwidth]{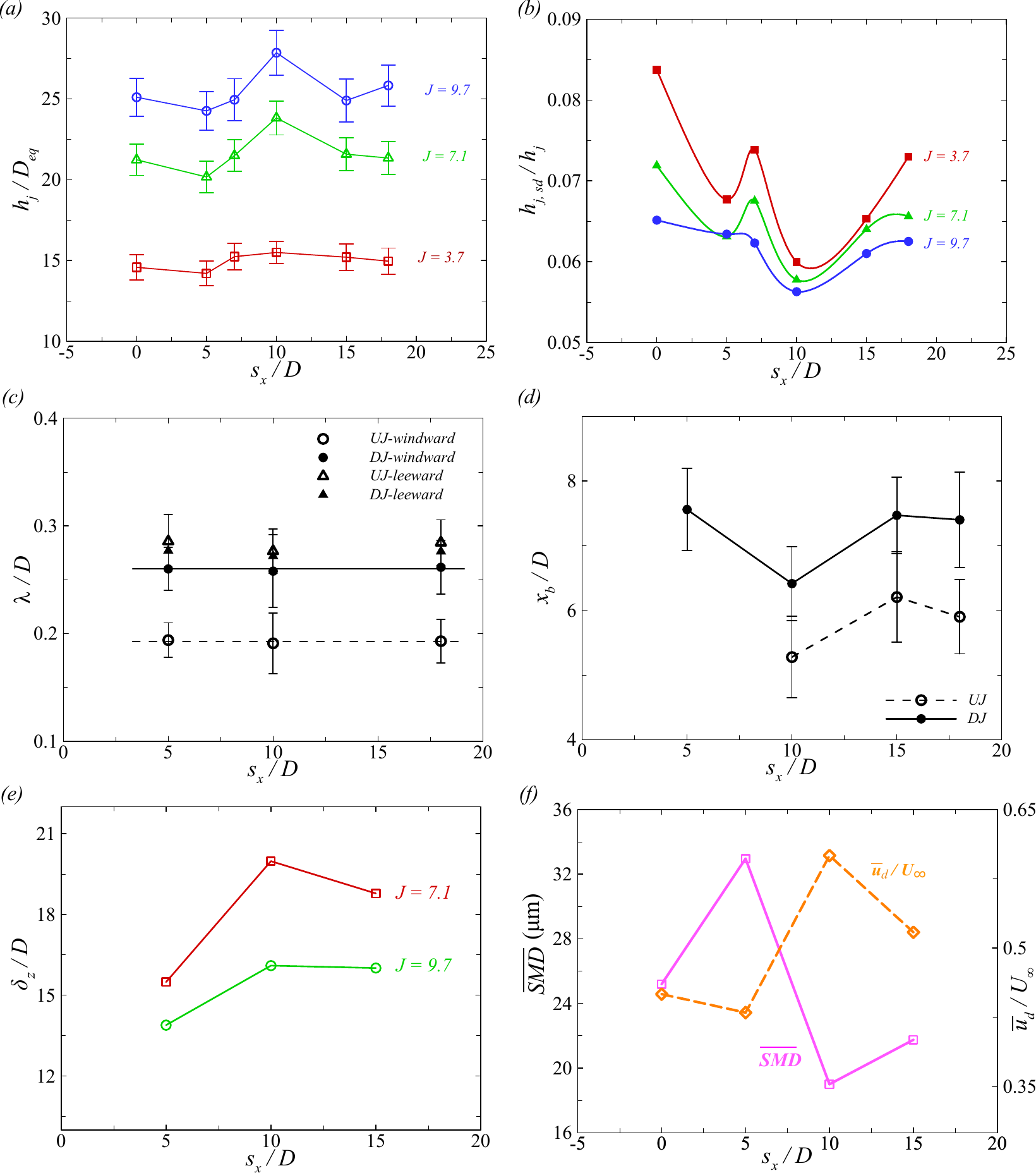}
	\caption{Summary of streamwise twin-jet interactions in a supersonic crossflow ($M_\infty=2.5$), highlighting the optimal jet spacing at $s_x/D=10$ in the moderate-spacing regime, where penetration height is highest, breakup length is lowest, and the mean SMD ($\overline{SMD}$) is smallest owing to catastrophic breakup through direct RTI. The plots show the variation with $s_x/D$ of (a) jet penetration height ($h_j/D$), (b) jet unsteadiness ($h_{j,sd}/D$), (c) initial destabilization wavelength ($\lambda/D$), (d) breakup length ($x_b/D$), (e) spanwise jet/spray deformation ($\delta_z/D$), and (f) mean SMD ($\overline{SMD}$).}
	\label{fig:Ch7.1_twin-jet summary}
\end{figure}

In the present study, we have experimentally investigated the breakup and atomization of streamwise twin liquid jets injected into a supersonic crossflow at $M_\infty=2.5$. The primary focus was to understand how the jet spacing ($s_x/D$) affects the instability mechanisms governing jet destabilization, breakup, and droplet production, which are driven mainly by the interactions between the upstream jet ($UJ$) and the downstream jet ($DJ$). The study spans jet spacings of $s_x/D=5$ to $18$ ($D$ being the jet diameter) and momentum flux ratios of $J=3.7$ to $9.7$. Over this range, $s_x/D$ strongly affects the jet penetration height ($h_j/D$) and its unsteadiness ($h_{j,sd}/D$), the destabilization wavelength ($\lambda/D$) and breakup length ($x_b/D$) of $UJ$ and $DJ$, and the size and velocity distributions of the spray droplets downstream, as summarized in Fig.~\ref{fig:Ch7.1_twin-jet summary} and discussed below.

Near the injector, where jet-jet interactions have not yet begun, the primary destabilization of the jets is independent of $s_x/D$. The windward surface of $UJ$, directly exposed to the supersonic crossflow, develops waves whose wavelength is consistent with RTI driven by crossflow acceleration, as expected, and agrees with earlier measurements for single jets and drops in high-speed crossflow. In contrast, the leeward surface of $UJ$ and both surfaces of $DJ$, which are shielded from direct crossflow acceleration, develop longer waves consistent with KHI driven by the (vertical) injection velocity of the jet itself, with wavelengths comparable to the theoretical KHI estimate. These wavelengths remain essentially unchanged across all $s_x/D$, confirming that the primary instabilities are set before the jets interact.

Away from the injection location, the interactions between $UJ$ and $DJ$ vary with $s_x/D$ through changes in the impingement of $UJ$ on $DJ$, the shielding of $DJ$ from the crossflow by $UJ$, and the impingement of downwash flow on $DJ$. Based on these variations, the twin-jet spacings are classified into three regimes.

In Regime 1, closely spaced jets ($s_x/D\leq7$), $UJ$ merges with $DJ$, greatly reducing the interaction of $DJ$ with the crossflow. This delays breakup and suppresses the spanwise deformation of $DJ$ seen at moderate spacing. The continuous merging of $UJ$ onto $DJ$ also restricts the transverse evolution of $DJ$, limiting its penetration into the crossflow. As a result, breakup of the merged jet is driven mainly by acceleration-induced RTI on liquid clumps, together with shear stripping at the lateral edges. This produces larger droplets with a broad size distribution that follows the gamma distribution characteristic of progressive, ligament-mediated breakup. The droplet volume PDFs confirm that most of the injected liquid remains in these larger droplets, giving the highest $\overline{SMD}$ of the three regimes at the far-downstream measurement location ($x=60D_{eq}$).

In Regime 2, moderate jet spacing ($7<s_x/D\leq10$), $UJ$ breaks up just upstream of $DJ$, so the jets no longer impinge continuously, while $UJ$ still shields $DJ$ effectively from the crossflow owing to the proximity of the jets. This combination of reduced impingement and continued shielding allows $DJ$ to penetrate farther into the crossflow, with the lowest penetration unsteadiness, and promotes earlier breakup (lower $x_b/D$). The higher penetration increases the direct interaction of $DJ$ with the crossflow, while impingement of $UJ$ breakup fluid and downwash flow onto $DJ$ drives greater spanwise deformation (higher $\delta_z/D$). Together, these promote the onset of RTI, which accelerates the flattened liquid and rapidly breaks it into fine droplets. This mechanism resembles that described by \citet{varga2003initial} for a small-diameter liquid jet in a coaxial high-speed gas stream, in which RTI develops on the accelerated crests of KHI waves, and the RTI-driven breakup of drops in high-speed flow \citep{joseph1999breakup}. This regime produces a spray with much smaller droplets and a narrow size distribution that departs markedly from the gamma distribution. Since the gamma distribution is characteristic of ligament-mediated breakup, this departure indicates that droplets at moderate spacing are produced instead through catastrophic breakup that bypasses the ligament-mediated route. The resulting $\overline{SMD}$ is the lowest of the three regimes, with an SMD-to-wavelength ratio comparable to that reported by \citet{varga2003initial},
further supporting catastrophic breakup as the droplet generation mechanism. The injected liquid is thus atomized into a large number of small droplets, demonstrating the atomization efficacy of twin liquid jets at this spacing.

In Regime 3, large jet spacing ($s_x/D>10$), $UJ$ atomizes well ahead of $DJ$. There is no impingement between the jets, and $UJ$ provides only limited shielding of $DJ$. With limited shielding, $DJ$ penetrates less, so a smaller fraction of its liquid interacts with the higher-velocity crossflow away from the wall, and breakup is delayed ($x_b/D$ is highest of the three regimes), postponing the onset of secondary atomization relative to Regime 2. The twin jets in this regime approach the behavior of an isolated $SJ$ in supersonic crossflow: surface breakup through KHI upstream of the column breakup location is combined with dominant acceleration-driven RTI breakup of liquid clumps beyond it. This produces relatively large droplets, as confirmed by the droplet volume PDFs, and a higher $\overline{SMD}$ than in Regime 2. As for Regime 1 and $SJ$, the droplet size distribution follows the gamma distribution, consistent with progressive, ligament-mediated breakup.

In summary, this study establishes an optimal jet spacing of $s_x/D\approx10$ (Regime 2), where shielding without impingement maximizes jet penetration, minimizes breakup length, and produces the smallest and most narrowly distributed droplets through catastrophic breakup by RTI. The droplet size PDFs support this conclusion: the close and large spacings and $SJ$ follow the gamma distribution, consistent with progressive, ligament-mediated breakup by combined KHI and RTI, whereas the moderate spacing departs markedly from it, consistent with rapid catastrophic breakup that bypasses the ligament-mediated route. At this spacing, distributing the mass flow rate of a single jet between two jets gives markedly better atomization than the close and large spacings and the equivalent $SJ$. These results provide practical guidance for multi-injector liquid fuel injection in supersonic crossflow applications, identifying moderate streamwise spacing as a key design parameter for enhanced atomization.

\begin{acknowledgments}
R.K. thanks Mr. Jaiprakash Anand for helping with the experiments. The authors acknowledge the use of AI-based tools (e.g.
Grammarly, ChatGPT, Claude) strictly limited to spelling, grammar correction, and paraphrasing; all methodology details, technical content,
analyses, and conclusions of the study are the authors’ own.
\end{acknowledgments}

%


\begin{thebibliography}{65}%
\makeatletter
\providecommand \@ifxundefined [1]{%
 \@ifx{#1\undefined}
}%
\providecommand \@ifnum [1]{%
 \ifnum #1\expandafter \@firstoftwo
 \else \expandafter \@secondoftwo
 \fi
}%
\providecommand \@ifx [1]{%
 \ifx #1\expandafter \@firstoftwo
 \else \expandafter \@secondoftwo
 \fi
}%
\providecommand \natexlab [1]{#1}%
\providecommand \enquote  [1]{``#1''}%
\providecommand \bibnamefont  [1]{#1}%
\providecommand \bibfnamefont [1]{#1}%
\providecommand \citenamefont [1]{#1}%
\providecommand \href@noop [0]{\@secondoftwo}%
\providecommand \href [0]{\begingroup \@sanitize@url \@href}%
\providecommand \@href[1]{\@@startlink{#1}\@@href}%
\providecommand \@@href[1]{\endgroup#1\@@endlink}%
\providecommand \@sanitize@url [0]{\catcode `\\12\catcode `\$12\catcode `\&12\catcode `\#12\catcode `\^12\catcode `\_12\catcode `\%12\relax}%
\providecommand \@@startlink[1]{}%
\providecommand \@@endlink[0]{}%
\providecommand \url  [0]{\begingroup\@sanitize@url \@url }%
\providecommand \@url [1]{\endgroup\@href {#1}{\urlprefix }}%
\providecommand \urlprefix  [0]{URL }%
\providecommand \Eprint [0]{\href }%
\providecommand \doibase [0]{https://doi.org/}%
\providecommand \selectlanguage [0]{\@gobble}%
\providecommand \bibinfo  [0]{\@secondoftwo}%
\providecommand \bibfield  [0]{\@secondoftwo}%
\providecommand \translation [1]{[#1]}%
\providecommand \BibitemOpen [0]{}%
\providecommand \bibitemStop [0]{}%
\providecommand \bibitemNoStop [0]{.\EOS\space}%
\providecommand \EOS [0]{\spacefactor3000\relax}%
\providecommand \BibitemShut  [1]{\csname bibitem#1\endcsname}%
\let\auto@bib@innerbib\@empty
\bibitem [{\citenamefont {Sathiyamoorthy}\ \emph {et~al.}(2020)\citenamefont {Sathiyamoorthy}, \citenamefont {Danish}, \citenamefont {Iyengar}, \citenamefont {Srinivas}, \citenamefont {Harikrishna}, \citenamefont {Muruganandam},\ and\ \citenamefont {Chakravarthy}}]{sathiyamoorthy2020penetration}%
  \BibitemOpen
  \bibfield  {author} {\bibinfo {author} {\bibfnamefont {K.}~\bibnamefont {Sathiyamoorthy}}, \bibinfo {author} {\bibfnamefont {T.~H.}\ \bibnamefont {Danish}}, \bibinfo {author} {\bibfnamefont {V.~S.}\ \bibnamefont {Iyengar}}, \bibinfo {author} {\bibfnamefont {J.}~\bibnamefont {Srinivas}}, \bibinfo {author} {\bibfnamefont {X.}~\bibnamefont {Harikrishna}}, \bibinfo {author} {\bibfnamefont {T.}~\bibnamefont {Muruganandam}},\ and\ \bibinfo {author} {\bibfnamefont {S.}~\bibnamefont {Chakravarthy}},\ }\bibfield  {title} {\bibinfo {title} {Penetration and combustion studies of tandem liquid jets in supersonic crossflow},\ }\href@noop {} {\bibfield  {journal} {\bibinfo  {journal} {Journal of Propulsion and Power}\ }\textbf {\bibinfo {volume} {36}},\ \bibinfo {pages} {920} (\bibinfo {year} {2020})}\BibitemShut {NoStop}%
\bibitem [{\citenamefont {Maikap}\ and\ \citenamefont {Rajagopal}(2025)}]{maikap2025flow}%
  \BibitemOpen
  \bibfield  {author} {\bibinfo {author} {\bibfnamefont {S.}~\bibnamefont {Maikap}}\ and\ \bibinfo {author} {\bibfnamefont {A.~K.}\ \bibnamefont {Rajagopal}},\ }\bibfield  {title} {\bibinfo {title} {Flow physics of supersonic crossflow with transversely injected jets in streamwise tandem configuration},\ }\href@noop {} {\bibfield  {journal} {\bibinfo  {journal} {Physics of Fluids}\ }\textbf {\bibinfo {volume} {37}} (\bibinfo {year} {2025})}\BibitemShut {NoStop}%
\bibitem [{\citenamefont {Lee}(2006)}]{S.H.lee2006characteristics}%
  \BibitemOpen
  \bibfield  {author} {\bibinfo {author} {\bibfnamefont {S.-H.}\ \bibnamefont {Lee}},\ }\bibfield  {title} {\bibinfo {title} {Characteristics of dual transverse injection in scramjet combustor, part 1: Mixing},\ }\href@noop {} {\bibfield  {journal} {\bibinfo  {journal} {Journal of Propulsion and Power}\ }\textbf {\bibinfo {volume} {22}},\ \bibinfo {pages} {1012} (\bibinfo {year} {2006})}\BibitemShut {NoStop}%
\bibitem [{\citenamefont {Sharma}\ \emph {et~al.}(2020)\citenamefont {Sharma}, \citenamefont {Eswaran},\ and\ \citenamefont {Chakraborty}}]{sharmaeshwaranIITH2020determination}%
  \BibitemOpen
  \bibfield  {author} {\bibinfo {author} {\bibfnamefont {V.}~\bibnamefont {Sharma}}, \bibinfo {author} {\bibfnamefont {V.}~\bibnamefont {Eswaran}},\ and\ \bibinfo {author} {\bibfnamefont {D.}~\bibnamefont {Chakraborty}},\ }\bibfield  {title} {\bibinfo {title} {Determination of optimal spacing between transverse jets in a scramjet engine},\ }\href@noop {} {\bibfield  {journal} {\bibinfo  {journal} {Aerospace Science and Technology}\ }\textbf {\bibinfo {volume} {96}},\ \bibinfo {pages} {105520} (\bibinfo {year} {2020})}\BibitemShut {NoStop}%
\bibitem [{\citenamefont {Smink}\ \emph {et~al.}(2026)\citenamefont {Smink}, \citenamefont {van~der Weide}, \citenamefont {de~Maag}, \citenamefont {Hoeijmakers},\ and\ \citenamefont {Venner}}]{smink2026numerical}%
  \BibitemOpen
  \bibfield  {author} {\bibinfo {author} {\bibfnamefont {J.~S.}\ \bibnamefont {Smink}}, \bibinfo {author} {\bibfnamefont {E.~T.}\ \bibnamefont {van~der Weide}}, \bibinfo {author} {\bibfnamefont {S.}~\bibnamefont {de~Maag}}, \bibinfo {author} {\bibfnamefont {H.~W.}\ \bibnamefont {Hoeijmakers}},\ and\ \bibinfo {author} {\bibfnamefont {C.~H.}\ \bibnamefont {Venner}},\ }\bibfield  {title} {\bibinfo {title} {Numerical and experimental study of tandem dual-jet injection into a supersonic cross-flow},\ }\href@noop {} {\bibfield  {journal} {\bibinfo  {journal} {Journal of Fluid Mechanics}\ }\textbf {\bibinfo {volume} {1042}},\ \bibinfo {pages} {A35} (\bibinfo {year} {2026})}\BibitemShut {NoStop}%
\bibitem [{\citenamefont {K{\'e}kesi}\ \emph {et~al.}(2019)\citenamefont {K{\'e}kesi}, \citenamefont {Altimira}, \citenamefont {Amberg},\ and\ \citenamefont {Wittberg}}]{kekesi2019interaction}%
  \BibitemOpen
  \bibfield  {author} {\bibinfo {author} {\bibfnamefont {T.}~\bibnamefont {K{\'e}kesi}}, \bibinfo {author} {\bibfnamefont {M.}~\bibnamefont {Altimira}}, \bibinfo {author} {\bibfnamefont {G.}~\bibnamefont {Amberg}},\ and\ \bibinfo {author} {\bibfnamefont {L.~P.}\ \bibnamefont {Wittberg}},\ }\bibfield  {title} {\bibinfo {title} {Interaction between two deforming liquid drops in tandem and various off-axis arrangements subject to uniform flow},\ }\href@noop {} {\bibfield  {journal} {\bibinfo  {journal} {International Journal of Multiphase Flow}\ }\textbf {\bibinfo {volume} {112}},\ \bibinfo {pages} {193} (\bibinfo {year} {2019})}\BibitemShut {NoStop}%
\bibitem [{\citenamefont {Wang}\ \emph {et~al.}(2021)\citenamefont {Wang}, \citenamefont {Hopfes}, \citenamefont {Giglmaier},\ and\ \citenamefont {Adams}}]{wang2021experimental}%
  \BibitemOpen
  \bibfield  {author} {\bibinfo {author} {\bibfnamefont {Z.}~\bibnamefont {Wang}}, \bibinfo {author} {\bibfnamefont {T.}~\bibnamefont {Hopfes}}, \bibinfo {author} {\bibfnamefont {M.}~\bibnamefont {Giglmaier}},\ and\ \bibinfo {author} {\bibfnamefont {N.~A.}\ \bibnamefont {Adams}},\ }\bibfield  {title} {\bibinfo {title} {Experimental investigation of shock-induced tandem droplet breakup},\ }\href@noop {} {\bibfield  {journal} {\bibinfo  {journal} {Physics of Fluids}\ }\textbf {\bibinfo {volume} {33}} (\bibinfo {year} {2021})}\BibitemShut {NoStop}%
\bibitem [{\citenamefont {Peng}\ \emph {et~al.}(2025)\citenamefont {Peng}, \citenamefont {Chen}, \citenamefont {Yan},\ and\ \citenamefont {Liu}}]{peng2025three}%
  \BibitemOpen
  \bibfield  {author} {\bibinfo {author} {\bibfnamefont {S.}~\bibnamefont {Peng}}, \bibinfo {author} {\bibfnamefont {F.}~\bibnamefont {Chen}}, \bibinfo {author} {\bibfnamefont {H.}~\bibnamefont {Yan}},\ and\ \bibinfo {author} {\bibfnamefont {F.}~\bibnamefont {Liu}},\ }\bibfield  {title} {\bibinfo {title} {Three-dimensional numerical simulation of tandem droplets accelerated by continuous uniform airflow},\ }\href@noop {} {\bibfield  {journal} {\bibinfo  {journal} {Physical Review Fluids}\ }\textbf {\bibinfo {volume} {10}},\ \bibinfo {pages} {024304} (\bibinfo {year} {2025})}\BibitemShut {NoStop}%
\bibitem [{\citenamefont {Takahashi}\ \emph {et~al.}(2010)\citenamefont {Takahashi}, \citenamefont {Ikegami}, \citenamefont {Masuya},\ and\ \citenamefont {Hirota}}]{takahashi2010extended}%
  \BibitemOpen
  \bibfield  {author} {\bibinfo {author} {\bibfnamefont {H.}~\bibnamefont {Takahashi}}, \bibinfo {author} {\bibfnamefont {S.}~\bibnamefont {Ikegami}}, \bibinfo {author} {\bibfnamefont {G.}~\bibnamefont {Masuya}},\ and\ \bibinfo {author} {\bibfnamefont {M.}~\bibnamefont {Hirota}},\ }\bibfield  {title} {\bibinfo {title} {Extended quantitative fluorescence imaging for multicomponent and staged injection into supersonic crossflows},\ }\href@noop {} {\bibfield  {journal} {\bibinfo  {journal} {Journal of Propulsion and Power}\ }\textbf {\bibinfo {volume} {26}},\ \bibinfo {pages} {798} (\bibinfo {year} {2010})}\BibitemShut {NoStop}%
\bibitem [{\citenamefont {Pudsey}\ \emph {et~al.}(2015)\citenamefont {Pudsey}, \citenamefont {Wheatley},\ and\ \citenamefont {Boyce}}]{pudsey2015behavior}%
  \BibitemOpen
  \bibfield  {author} {\bibinfo {author} {\bibfnamefont {A.~S.}\ \bibnamefont {Pudsey}}, \bibinfo {author} {\bibfnamefont {V.}~\bibnamefont {Wheatley}},\ and\ \bibinfo {author} {\bibfnamefont {R.~R.}\ \bibnamefont {Boyce}},\ }\bibfield  {title} {\bibinfo {title} {Behavior of multiple-jet interactions in a hypersonic boundary layer},\ }\href@noop {} {\bibfield  {journal} {\bibinfo  {journal} {Journal of Propulsion and Power}\ }\textbf {\bibinfo {volume} {31}},\ \bibinfo {pages} {144} (\bibinfo {year} {2015})}\BibitemShut {NoStop}%
\bibitem [{\citenamefont {Zhao}\ \emph {et~al.}(2019)\citenamefont {Zhao}, \citenamefont {Bian}, \citenamefont {Li},\ and\ \citenamefont {Ye}}]{zhao2019large}%
  \BibitemOpen
  \bibfield  {author} {\bibinfo {author} {\bibfnamefont {M.}~\bibnamefont {Zhao}}, \bibinfo {author} {\bibfnamefont {Y.}~\bibnamefont {Bian}}, \bibinfo {author} {\bibfnamefont {Q.}~\bibnamefont {Li}},\ and\ \bibinfo {author} {\bibfnamefont {T.}~\bibnamefont {Ye}},\ }\bibfield  {title} {\bibinfo {title} {Large eddy simulation of transverse single/double jet in supersonic crossflow},\ }\href@noop {} {\bibfield  {journal} {\bibinfo  {journal} {Aerospace Science and Technology}\ }\textbf {\bibinfo {volume} {89}},\ \bibinfo {pages} {31} (\bibinfo {year} {2019})}\BibitemShut {NoStop}%
\bibitem [{\citenamefont {MVV}\ and\ \citenamefont {Rajagopal}(2025)}]{mvv2025experimental}%
  \BibitemOpen
  \bibfield  {author} {\bibinfo {author} {\bibfnamefont {S.}~\bibnamefont {MVV}}\ and\ \bibinfo {author} {\bibfnamefont {A.~K.}\ \bibnamefont {Rajagopal}},\ }\bibfield  {title} {\bibinfo {title} {Experimental investigation of air-assisted liquid injection in supersonic crossflow},\ }\href@noop {} {\bibfield  {journal} {\bibinfo  {journal} {Physics of Fluids}\ }\textbf {\bibinfo {volume} {37}} (\bibinfo {year} {2025})}\BibitemShut {NoStop}%
\bibitem [{\citenamefont {Zhao}\ \emph {et~al.}(2022)\citenamefont {Zhao}, \citenamefont {Yan}, \citenamefont {Wu}, \citenamefont {Lin}, \citenamefont {Tong},\ and\ \citenamefont {Nie}}]{zhao2022numerical}%
  \BibitemOpen
  \bibfield  {author} {\bibinfo {author} {\bibfnamefont {J.}~\bibnamefont {Zhao}}, \bibinfo {author} {\bibfnamefont {C.}~\bibnamefont {Yan}}, \bibinfo {author} {\bibfnamefont {L.}~\bibnamefont {Wu}}, \bibinfo {author} {\bibfnamefont {W.}~\bibnamefont {Lin}}, \bibinfo {author} {\bibfnamefont {Y.}~\bibnamefont {Tong}},\ and\ \bibinfo {author} {\bibfnamefont {W.}~\bibnamefont {Nie}},\ }\bibfield  {title} {\bibinfo {title} {Numerical simulation of single/double liquid jets in supersonic crossflows},\ }\href@noop {} {\bibfield  {journal} {\bibinfo  {journal} {Aerospace Science and Technology}\ }\textbf {\bibinfo {volume} {120}},\ \bibinfo {pages} {107289} (\bibinfo {year} {2022})}\BibitemShut {NoStop}%
\bibitem [{\citenamefont {Essel}\ \emph {et~al.}(2023)\citenamefont {Essel}, \citenamefont {Balachandar},\ and\ \citenamefont {Tachie}}]{essel2023effects}%
  \BibitemOpen
  \bibfield  {author} {\bibinfo {author} {\bibfnamefont {E.~E.}\ \bibnamefont {Essel}}, \bibinfo {author} {\bibfnamefont {R.}~\bibnamefont {Balachandar}},\ and\ \bibinfo {author} {\bibfnamefont {M.~F.}\ \bibnamefont {Tachie}},\ }\bibfield  {title} {\bibinfo {title} {Effects of sheltering on the unsteady wake dynamics of tandem cylinders mounted in a turbulent boundary layer},\ }\href@noop {} {\bibfield  {journal} {\bibinfo  {journal} {Journal of Fluid Mechanics}\ }\textbf {\bibinfo {volume} {954}},\ \bibinfo {pages} {A40} (\bibinfo {year} {2023})}\BibitemShut {NoStop}%
\bibitem [{\citenamefont {Ouedraogo}\ and\ \citenamefont {Essel}(2023)}]{ouedraogo2023unsteady}%
  \BibitemOpen
  \bibfield  {author} {\bibinfo {author} {\bibfnamefont {N.~F.}\ \bibnamefont {Ouedraogo}}\ and\ \bibinfo {author} {\bibfnamefont {E.~E.}\ \bibnamefont {Essel}},\ }\bibfield  {title} {\bibinfo {title} {Unsteady wake interference of unequal-height tandem cylinders mounted in a turbulent boundary layer},\ }\href@noop {} {\bibfield  {journal} {\bibinfo  {journal} {Journal of Fluid Mechanics}\ }\textbf {\bibinfo {volume} {977}},\ \bibinfo {pages} {A52} (\bibinfo {year} {2023})}\BibitemShut {NoStop}%
\bibitem [{\citenamefont {Wang}\ and\ \citenamefont {Han}(2023)}]{wang2023numerical}%
  \BibitemOpen
  \bibfield  {author} {\bibinfo {author} {\bibfnamefont {J.}~\bibnamefont {Wang}}\ and\ \bibinfo {author} {\bibfnamefont {G.}~\bibnamefont {Han}},\ }\bibfield  {title} {\bibinfo {title} {Numerical studies of flow patterns and fuel distribution of tandem-arranged multi jets in a hypersonic crossflow},\ }\href@noop {} {\bibfield  {journal} {\bibinfo  {journal} {Aerospace Science and Technology}\ }\textbf {\bibinfo {volume} {139}},\ \bibinfo {pages} {108383} (\bibinfo {year} {2023})}\BibitemShut {NoStop}%
\bibitem [{\citenamefont {Curran}\ and\ \citenamefont {Murthy}(2001)}]{curran2001scramjet}%
  \BibitemOpen
  \bibfield  {author} {\bibinfo {author} {\bibfnamefont {E.}~\bibnamefont {Curran}}\ and\ \bibinfo {author} {\bibfnamefont {S.}~\bibnamefont {Murthy}},\ }\href {https://books.google.co.in/books?id=bzhwWw7eAr0C} {\emph {\bibinfo {title} {Scramjet Propulsion}}},\ Progress in astronautics and aeronautics\ (\bibinfo  {publisher} {American Institute of Aeronautics \& Astronautics},\ \bibinfo {year} {2001})\BibitemShut {NoStop}%
\bibitem [{\citenamefont {Schetz}\ \emph {et~al.}(1980{\natexlab{a}})\citenamefont {Schetz}, \citenamefont {Kush~Jr},\ and\ \citenamefont {Joshi}}]{schetz1980wave}%
  \BibitemOpen
  \bibfield  {author} {\bibinfo {author} {\bibfnamefont {J.}~\bibnamefont {Schetz}}, \bibinfo {author} {\bibfnamefont {E.}~\bibnamefont {Kush~Jr}},\ and\ \bibinfo {author} {\bibfnamefont {P.}~\bibnamefont {Joshi}},\ }\bibfield  {title} {\bibinfo {title} {Wave phenomena in liquid jet breakup in a supersonic crossflow},\ }\href@noop {} {\bibfield  {journal} {\bibinfo  {journal} {AIAA journal}\ }\textbf {\bibinfo {volume} {18}},\ \bibinfo {pages} {774} (\bibinfo {year} {1980}{\natexlab{a}})}\BibitemShut {NoStop}%
\bibitem [{\citenamefont {Xiao}\ \emph {et~al.}(2016)\citenamefont {Xiao}, \citenamefont {Wang}, \citenamefont {Sun}, \citenamefont {Liang},\ and\ \citenamefont {Liu}}]{xiao2016large}%
  \BibitemOpen
  \bibfield  {author} {\bibinfo {author} {\bibfnamefont {F.}~\bibnamefont {Xiao}}, \bibinfo {author} {\bibfnamefont {Z.}~\bibnamefont {Wang}}, \bibinfo {author} {\bibfnamefont {M.}~\bibnamefont {Sun}}, \bibinfo {author} {\bibfnamefont {J.}~\bibnamefont {Liang}},\ and\ \bibinfo {author} {\bibfnamefont {N.}~\bibnamefont {Liu}},\ }\bibfield  {title} {\bibinfo {title} {Large eddy simulation of liquid jet primary breakup in supersonic air crossflow},\ }\href@noop {} {\bibfield  {journal} {\bibinfo  {journal} {International Journal of Multiphase Flow}\ }\textbf {\bibinfo {volume} {87}},\ \bibinfo {pages} {229} (\bibinfo {year} {2016})}\BibitemShut {NoStop}%
\bibitem [{\citenamefont {Ganapathisubramani}\ \emph {et~al.}(2007)\citenamefont {Ganapathisubramani}, \citenamefont {Clemens},\ and\ \citenamefont {Dolling}}]{ganapathisubramani2007effects}%
  \BibitemOpen
  \bibfield  {author} {\bibinfo {author} {\bibfnamefont {B.}~\bibnamefont {Ganapathisubramani}}, \bibinfo {author} {\bibfnamefont {N.}~\bibnamefont {Clemens}},\ and\ \bibinfo {author} {\bibfnamefont {D.}~\bibnamefont {Dolling}},\ }\bibfield  {title} {\bibinfo {title} {Effects of upstream boundary layer on the unsteadiness of shock-induced separation},\ }\href@noop {} {\bibfield  {journal} {\bibinfo  {journal} {Journal of fluid Mechanics}\ }\textbf {\bibinfo {volume} {585}},\ \bibinfo {pages} {369} (\bibinfo {year} {2007})}\BibitemShut {NoStop}%
\bibitem [{\citenamefont {Medipati}\ \emph {et~al.}(2023)\citenamefont {Medipati}, \citenamefont {Deivandren},\ and\ \citenamefont {Govardhan}}]{medipati2023liquid}%
  \BibitemOpen
  \bibfield  {author} {\bibinfo {author} {\bibfnamefont {C.}~\bibnamefont {Medipati}}, \bibinfo {author} {\bibfnamefont {S.}~\bibnamefont {Deivandren}},\ and\ \bibinfo {author} {\bibfnamefont {R.}~\bibnamefont {Govardhan}},\ }\bibfield  {title} {\bibinfo {title} {Liquid jet injection in supersonic crossflow: Self-induced jet oscillations and its effects},\ }\href@noop {} {\bibfield  {journal} {\bibinfo  {journal} {International Journal of Multiphase Flow}\ }\textbf {\bibinfo {volume} {158}},\ \bibinfo {pages} {104265} (\bibinfo {year} {2023})}\BibitemShut {NoStop}%
\bibitem [{\citenamefont {Lin}\ \emph {et~al.}(2004)\citenamefont {Lin}, \citenamefont {Kennedy},\ and\ \citenamefont {Jackson}}]{linK.C_dropsize2004structures}%
  \BibitemOpen
  \bibfield  {author} {\bibinfo {author} {\bibfnamefont {K.-C.}\ \bibnamefont {Lin}}, \bibinfo {author} {\bibfnamefont {P.}~\bibnamefont {Kennedy}},\ and\ \bibinfo {author} {\bibfnamefont {T.}~\bibnamefont {Jackson}},\ }\bibfield  {title} {\bibinfo {title} {Structures of water jets in a mach 1.94 supersonic crossflow},\ }in\ \href@noop {} {\emph {\bibinfo {booktitle} {42nd AIAA Aerospace Sciences Meeting and Exhibit}}}\ (\bibinfo {year} {2004})\ p.\ \bibinfo {pages} {971}\BibitemShut {NoStop}%
\bibitem [{\citenamefont {Erdem}\ \emph {et~al.}(2014)\citenamefont {Erdem}, \citenamefont {Kontis},\ and\ \citenamefont {Saravanan}}]{erdem&Kontis&sarvanan2014penetration}%
  \BibitemOpen
  \bibfield  {author} {\bibinfo {author} {\bibfnamefont {E.}~\bibnamefont {Erdem}}, \bibinfo {author} {\bibfnamefont {K.}~\bibnamefont {Kontis}},\ and\ \bibinfo {author} {\bibfnamefont {S.}~\bibnamefont {Saravanan}},\ }\bibfield  {title} {\bibinfo {title} {Penetration characteristics of air, carbon dioxide and helium transverse sonic jets in mach 5 cross flow},\ }\href@noop {} {\bibfield  {journal} {\bibinfo  {journal} {Sensors}\ }\textbf {\bibinfo {volume} {14}},\ \bibinfo {pages} {23462} (\bibinfo {year} {2014})}\BibitemShut {NoStop}%
\bibitem [{\citenamefont {Gruber}\ \emph {et~al.}(1995)\citenamefont {Gruber}, \citenamefont {Nejad},\ and\ \citenamefont {Dutton}}]{gruber1995circular}%
  \BibitemOpen
  \bibfield  {author} {\bibinfo {author} {\bibfnamefont {M.}~\bibnamefont {Gruber}}, \bibinfo {author} {\bibfnamefont {A.}~\bibnamefont {Nejad}},\ and\ \bibinfo {author} {\bibfnamefont {J.}~\bibnamefont {Dutton}},\ }\bibfield  {title} {\bibinfo {title} {Circular and elliptical transverse injection into a supersonic crossflow-the role of large-scale structures},\ }in\ \href@noop {} {\emph {\bibinfo {booktitle} {Fluid Dynamics Conference}}}\ (\bibinfo {year} {1995})\ p.\ \bibinfo {pages} {2150}\BibitemShut {NoStop}%
\bibitem [{\citenamefont {Munuswamy}(2020)}]{munuswamythesis2020jet}%
  \BibitemOpen
  \bibfield  {author} {\bibinfo {author} {\bibfnamefont {N.}~\bibnamefont {Munuswamy}},\ }\emph {\bibinfo {title} {Jet Injection into supersonic crossflow: flowfield and mixing studies}},\ \href@noop {} {Ph.D. thesis} (\bibinfo {year} {2020})\BibitemShut {NoStop}%
\bibitem [{\citenamefont {Portz}\ and\ \citenamefont {Segal}(2006)}]{portz&segal2006penetration}%
  \BibitemOpen
  \bibfield  {author} {\bibinfo {author} {\bibfnamefont {R.}~\bibnamefont {Portz}}\ and\ \bibinfo {author} {\bibfnamefont {C.}~\bibnamefont {Segal}},\ }\bibfield  {title} {\bibinfo {title} {Penetration of gaseous jets in supersonic flows},\ }\href@noop {} {\bibfield  {journal} {\bibinfo  {journal} {AIAA journal}\ }\textbf {\bibinfo {volume} {44}},\ \bibinfo {pages} {2426} (\bibinfo {year} {2006})}\BibitemShut {NoStop}%
\bibitem [{\citenamefont {Pizzaia}\ and\ \citenamefont {Rossmann}(2018)}]{pizzaia&Rossmann2018effect}%
  \BibitemOpen
  \bibfield  {author} {\bibinfo {author} {\bibfnamefont {A.}~\bibnamefont {Pizzaia}}\ and\ \bibinfo {author} {\bibfnamefont {T.}~\bibnamefont {Rossmann}},\ }\bibfield  {title} {\bibinfo {title} {Effect of boundary layer thickness on transverse sonic jet mixing in a supersonic turbulent crossflow},\ }\href@noop {} {\bibfield  {journal} {\bibinfo  {journal} {Physics of Fluids}\ }\textbf {\bibinfo {volume} {30}} (\bibinfo {year} {2018})}\BibitemShut {NoStop}%
\bibitem [{\citenamefont {Fries}\ \emph {et~al.}(2021)\citenamefont {Fries}, \citenamefont {Ranjan},\ and\ \citenamefont {Menon}}]{fries&menon2021turbulent}%
  \BibitemOpen
  \bibfield  {author} {\bibinfo {author} {\bibfnamefont {D.}~\bibnamefont {Fries}}, \bibinfo {author} {\bibfnamefont {D.}~\bibnamefont {Ranjan}},\ and\ \bibinfo {author} {\bibfnamefont {S.}~\bibnamefont {Menon}},\ }\bibfield  {title} {\bibinfo {title} {Turbulent mixing and trajectories of jets in a supersonic cross-flow with different injectants},\ }\href@noop {} {\bibfield  {journal} {\bibinfo  {journal} {Journal of Fluid Mechanics}\ }\textbf {\bibinfo {volume} {911}},\ \bibinfo {pages} {A45} (\bibinfo {year} {2021})}\BibitemShut {NoStop}%
\bibitem [{\citenamefont {Sun}\ and\ \citenamefont {Hu}(2018)}]{Mingbosun_JFM_trailingvortices2018formation}%
  \BibitemOpen
  \bibfield  {author} {\bibinfo {author} {\bibfnamefont {M.}~\bibnamefont {Sun}}\ and\ \bibinfo {author} {\bibfnamefont {Z.}~\bibnamefont {Hu}},\ }\bibfield  {title} {\bibinfo {title} {Formation of surface trailing counter-rotating vortex pairs downstream of a sonic jet in a supersonic cross-flow},\ }\href@noop {} {\bibfield  {journal} {\bibinfo  {journal} {Journal of Fluid Mechanics}\ }\textbf {\bibinfo {volume} {850}},\ \bibinfo {pages} {551} (\bibinfo {year} {2018})}\BibitemShut {NoStop}%
\bibitem [{\citenamefont {Erdem}\ and\ \citenamefont {Kontis}(2021)}]{erdem&Kontis2021experimental}%
  \BibitemOpen
  \bibfield  {author} {\bibinfo {author} {\bibfnamefont {E.}~\bibnamefont {Erdem}}\ and\ \bibinfo {author} {\bibfnamefont {K.}~\bibnamefont {Kontis}},\ }\bibfield  {title} {\bibinfo {title} {Experimental investigation of sonic transverse jets in mach 5 crossflow},\ }\href@noop {} {\bibfield  {journal} {\bibinfo  {journal} {Aerospace Science and Technology}\ }\textbf {\bibinfo {volume} {110}},\ \bibinfo {pages} {106419} (\bibinfo {year} {2021})}\BibitemShut {NoStop}%
\bibitem [{\citenamefont {Munuswamy}\ and\ \citenamefont {Govardhan}(2022)}]{munuswamy&govardhan2022shock}%
  \BibitemOpen
  \bibfield  {author} {\bibinfo {author} {\bibfnamefont {N.}~\bibnamefont {Munuswamy}}\ and\ \bibinfo {author} {\bibfnamefont {R.~N.}\ \bibnamefont {Govardhan}},\ }\bibfield  {title} {\bibinfo {title} {Shock wave boundary layer interactions in sonic gas jet injection into supersonic crossflow},\ }\href@noop {} {\bibfield  {journal} {\bibinfo  {journal} {Experiments in Fluids}\ }\textbf {\bibinfo {volume} {63}},\ \bibinfo {pages} {141} (\bibinfo {year} {2022})}\BibitemShut {NoStop}%
\bibitem [{\citenamefont {Schetz}\ \emph {et~al.}(1980{\natexlab{b}})\citenamefont {Schetz}, \citenamefont {Kush~Jr},\ and\ \citenamefont {Joshi}}]{schetz&Kush&Joshi1980wave}%
  \BibitemOpen
  \bibfield  {author} {\bibinfo {author} {\bibfnamefont {J.}~\bibnamefont {Schetz}}, \bibinfo {author} {\bibfnamefont {E.}~\bibnamefont {Kush~Jr}},\ and\ \bibinfo {author} {\bibfnamefont {P.}~\bibnamefont {Joshi}},\ }\bibfield  {title} {\bibinfo {title} {Wave phenomena in liquid jet breakup in a supersonic crossflow},\ }\href@noop {} {\bibfield  {journal} {\bibinfo  {journal} {AIAA journal}\ }\textbf {\bibinfo {volume} {18}},\ \bibinfo {pages} {774} (\bibinfo {year} {1980}{\natexlab{b}})}\BibitemShut {NoStop}%
\bibitem [{\citenamefont {Lin}\ \emph {et~al.}(2002)\citenamefont {Lin}, \citenamefont {Kennedy},\ and\ \citenamefont {Jackson}}]{K.C.lin_penetrationcorrelation2002penetration}%
  \BibitemOpen
  \bibfield  {author} {\bibinfo {author} {\bibfnamefont {K.-C.}\ \bibnamefont {Lin}}, \bibinfo {author} {\bibfnamefont {P.}~\bibnamefont {Kennedy}},\ and\ \bibinfo {author} {\bibfnamefont {T.}~\bibnamefont {Jackson}},\ }\bibfield  {title} {\bibinfo {title} {Penetration heights of liquid jets in high-speed crossflows},\ }in\ \href@noop {} {\emph {\bibinfo {booktitle} {40th AIAA Aerospace Sciences Meeting \& Exhibit}}}\ (\bibinfo {year} {2002})\ p.\ \bibinfo {pages} {873}\BibitemShut {NoStop}%
\bibitem [{\citenamefont {Hu}\ \emph {et~al.}(2019)\citenamefont {Hu}, \citenamefont {Li}, \citenamefont {Li},\ and\ \citenamefont {Li}}]{hu2019effects}%
  \BibitemOpen
  \bibfield  {author} {\bibinfo {author} {\bibfnamefont {R.}~\bibnamefont {Hu}}, \bibinfo {author} {\bibfnamefont {Q.}~\bibnamefont {Li}}, \bibinfo {author} {\bibfnamefont {C.}~\bibnamefont {Li}},\ and\ \bibinfo {author} {\bibfnamefont {C.}~\bibnamefont {Li}},\ }\bibfield  {title} {\bibinfo {title} {Effects of an accompanied gas jet on transverse liquid injection in a supersonic crossflow},\ }\href@noop {} {\bibfield  {journal} {\bibinfo  {journal} {Acta Astronautica}\ }\textbf {\bibinfo {volume} {159}},\ \bibinfo {pages} {440} (\bibinfo {year} {2019})}\BibitemShut {NoStop}%
\bibitem [{\citenamefont {Jones}\ and\ \citenamefont {Menon}(2019)}]{jones2019liquid}%
  \BibitemOpen
  \bibfield  {author} {\bibinfo {author} {\bibfnamefont {H.}~\bibnamefont {Jones}}\ and\ \bibinfo {author} {\bibfnamefont {S.}~\bibnamefont {Menon}},\ }\bibfield  {title} {\bibinfo {title} {Liquid jet penetration and breakup in a free supersonic gas jet},\ }\href@noop {} {\bibfield  {journal} {\bibinfo  {journal} {Experiments in Fluids}\ }\textbf {\bibinfo {volume} {60}},\ \bibinfo {pages} {1} (\bibinfo {year} {2019})}\BibitemShut {NoStop}%
\bibitem [{\citenamefont {Vanyai}\ \emph {et~al.}(2019)\citenamefont {Vanyai}, \citenamefont {Grieve}, \citenamefont {Street}, \citenamefont {Denman}, \citenamefont {McIntyre}, \citenamefont {Veeraragavan}, \citenamefont {Wheatley},\ and\ \citenamefont {Smart}}]{vanyai2019fundamental}%
  \BibitemOpen
  \bibfield  {author} {\bibinfo {author} {\bibfnamefont {T.}~\bibnamefont {Vanyai}}, \bibinfo {author} {\bibfnamefont {S.}~\bibnamefont {Grieve}}, \bibinfo {author} {\bibfnamefont {O.}~\bibnamefont {Street}}, \bibinfo {author} {\bibfnamefont {Z.}~\bibnamefont {Denman}}, \bibinfo {author} {\bibfnamefont {T.}~\bibnamefont {McIntyre}}, \bibinfo {author} {\bibfnamefont {A.}~\bibnamefont {Veeraragavan}}, \bibinfo {author} {\bibfnamefont {V.}~\bibnamefont {Wheatley}},\ and\ \bibinfo {author} {\bibfnamefont {M.}~\bibnamefont {Smart}},\ }\bibfield  {title} {\bibinfo {title} {Fundamental scramjet combustion experiments using hydrocarbon fuel},\ }\href@noop {} {\bibfield  {journal} {\bibinfo  {journal} {Journal of Propulsion and Power}\ }\textbf {\bibinfo {volume} {35}},\ \bibinfo {pages} {953} (\bibinfo {year} {2019})}\BibitemShut {NoStop}%
\bibitem [{\citenamefont {Zhao}\ \emph {et~al.}(2021)\citenamefont {Zhao}, \citenamefont {Ren}, \citenamefont {Tong}, \citenamefont {Lin},\ and\ \citenamefont {Nie}}]{zhao2021atomization}%
  \BibitemOpen
  \bibfield  {author} {\bibinfo {author} {\bibfnamefont {J.}~\bibnamefont {Zhao}}, \bibinfo {author} {\bibfnamefont {Y.}~\bibnamefont {Ren}}, \bibinfo {author} {\bibfnamefont {Y.}~\bibnamefont {Tong}}, \bibinfo {author} {\bibfnamefont {W.}~\bibnamefont {Lin}},\ and\ \bibinfo {author} {\bibfnamefont {W.}~\bibnamefont {Nie}},\ }\bibfield  {title} {\bibinfo {title} {Atomization of a liquid jet in supersonic crossflow in a combustion chamber with an expanded section},\ }\href@noop {} {\bibfield  {journal} {\bibinfo  {journal} {Acta Astronautica}\ }\textbf {\bibinfo {volume} {180}},\ \bibinfo {pages} {35} (\bibinfo {year} {2021})}\BibitemShut {NoStop}%
\bibitem [{\citenamefont {Fdida}\ \emph {et~al.}(2022)\citenamefont {Fdida}, \citenamefont {Mallart-Martinez}, \citenamefont {Le~Pichon},\ and\ \citenamefont {Vincent-Randonnier}}]{fdida2022penetration}%
  \BibitemOpen
  \bibfield  {author} {\bibinfo {author} {\bibfnamefont {N.}~\bibnamefont {Fdida}}, \bibinfo {author} {\bibfnamefont {N.}~\bibnamefont {Mallart-Martinez}}, \bibinfo {author} {\bibfnamefont {T.}~\bibnamefont {Le~Pichon}},\ and\ \bibinfo {author} {\bibfnamefont {A.}~\bibnamefont {Vincent-Randonnier}},\ }\bibfield  {title} {\bibinfo {title} {Penetration of a kerosene liquid jet injected in a high temperature mach 2 supersonic crossflow},\ }\href@noop {} {\bibfield  {journal} {\bibinfo  {journal} {Experiments in Fluids}\ }\textbf {\bibinfo {volume} {63}},\ \bibinfo {pages} {154} (\bibinfo {year} {2022})}\BibitemShut {NoStop}%
\bibitem [{\citenamefont {Li}\ \emph {et~al.}(2019)\citenamefont {Li}, \citenamefont {Li}, \citenamefont {Xiao}, \citenamefont {Li},\ and\ \citenamefont {Zhu}}]{C.li_jetinsupersonic2019experimental}%
  \BibitemOpen
  \bibfield  {author} {\bibinfo {author} {\bibfnamefont {C.}~\bibnamefont {Li}}, \bibinfo {author} {\bibfnamefont {C.}~\bibnamefont {Li}}, \bibinfo {author} {\bibfnamefont {F.}~\bibnamefont {Xiao}}, \bibinfo {author} {\bibfnamefont {Q.}~\bibnamefont {Li}},\ and\ \bibinfo {author} {\bibfnamefont {Y.}~\bibnamefont {Zhu}},\ }\bibfield  {title} {\bibinfo {title} {Experimental study of spray characteristics of liquid jets in supersonic crossflow},\ }\href@noop {} {\bibfield  {journal} {\bibinfo  {journal} {Aerospace Science and Technology}\ }\textbf {\bibinfo {volume} {95}},\ \bibinfo {pages} {105426} (\bibinfo {year} {2019})}\BibitemShut {NoStop}%
\bibitem [{\citenamefont {Engel}(1958)}]{engel1958fragmentation}%
  \BibitemOpen
  \bibfield  {author} {\bibinfo {author} {\bibfnamefont {O.~G.}\ \bibnamefont {Engel}},\ }\bibfield  {title} {\bibinfo {title} {Fragmentation of waterdrops in the zone},\ }\href@noop {} {\bibfield  {journal} {\bibinfo  {journal} {Journal of Research of the National Bureau of Standards}\ }\textbf {\bibinfo {volume} {60}},\ \bibinfo {pages} {245} (\bibinfo {year} {1958})}\BibitemShut {NoStop}%
\bibitem [{\citenamefont {Pilch}\ and\ \citenamefont {Erdman}(1987)}]{pilch1987use}%
  \BibitemOpen
  \bibfield  {author} {\bibinfo {author} {\bibfnamefont {M.}~\bibnamefont {Pilch}}\ and\ \bibinfo {author} {\bibfnamefont {C.}~\bibnamefont {Erdman}},\ }\bibfield  {title} {\bibinfo {title} {Use of breakup time data and velocity history data to predict the maximum size of stable fragments for acceleration-induced breakup of a liquid drop},\ }\href@noop {} {\bibfield  {journal} {\bibinfo  {journal} {International journal of multiphase flow}\ }\textbf {\bibinfo {volume} {13}},\ \bibinfo {pages} {741} (\bibinfo {year} {1987})}\BibitemShut {NoStop}%
\bibitem [{\citenamefont {Hsiang}\ and\ \citenamefont {Faeth}(1992)}]{hsiang1992near}%
  \BibitemOpen
  \bibfield  {author} {\bibinfo {author} {\bibfnamefont {L.-P.}\ \bibnamefont {Hsiang}}\ and\ \bibinfo {author} {\bibfnamefont {G.~M.}\ \bibnamefont {Faeth}},\ }\bibfield  {title} {\bibinfo {title} {Near-limit drop deformation and secondary breakup},\ }\href@noop {} {\bibfield  {journal} {\bibinfo  {journal} {International journal of multiphase flow}\ }\textbf {\bibinfo {volume} {18}},\ \bibinfo {pages} {635} (\bibinfo {year} {1992})}\BibitemShut {NoStop}%
\bibitem [{\citenamefont {Liu}\ and\ \citenamefont {Reitz}(1997)}]{liu1997analysis}%
  \BibitemOpen
  \bibfield  {author} {\bibinfo {author} {\bibfnamefont {Z.}~\bibnamefont {Liu}}\ and\ \bibinfo {author} {\bibfnamefont {R.}~\bibnamefont {Reitz}},\ }\bibfield  {title} {\bibinfo {title} {An analysis of the distortion and breakup mechanisms of high speed liquid drops},\ }\href@noop {} {\bibfield  {journal} {\bibinfo  {journal} {International journal of multiphase flow}\ }\textbf {\bibinfo {volume} {23}},\ \bibinfo {pages} {631} (\bibinfo {year} {1997})}\BibitemShut {NoStop}%
\bibitem [{\citenamefont {Joseph}\ \emph {et~al.}(1999)\citenamefont {Joseph}, \citenamefont {Belanger},\ and\ \citenamefont {Beavers}}]{joseph1999breakup}%
  \BibitemOpen
  \bibfield  {author} {\bibinfo {author} {\bibfnamefont {D.~D.}\ \bibnamefont {Joseph}}, \bibinfo {author} {\bibfnamefont {J.}~\bibnamefont {Belanger}},\ and\ \bibinfo {author} {\bibfnamefont {G.}~\bibnamefont {Beavers}},\ }\bibfield  {title} {\bibinfo {title} {Breakup of a liquid drop suddenly exposed to a high-speed airstream},\ }\href@noop {} {\bibfield  {journal} {\bibinfo  {journal} {International Journal of Multiphase Flow}\ }\textbf {\bibinfo {volume} {25}},\ \bibinfo {pages} {1263} (\bibinfo {year} {1999})}\BibitemShut {NoStop}%
\bibitem [{\citenamefont {Varga}\ \emph {et~al.}(2003)\citenamefont {Varga}, \citenamefont {Lasheras},\ and\ \citenamefont {Hopfinger}}]{varga2003initial}%
  \BibitemOpen
  \bibfield  {author} {\bibinfo {author} {\bibfnamefont {C.~M.}\ \bibnamefont {Varga}}, \bibinfo {author} {\bibfnamefont {J.~C.}\ \bibnamefont {Lasheras}},\ and\ \bibinfo {author} {\bibfnamefont {E.~J.}\ \bibnamefont {Hopfinger}},\ }\bibfield  {title} {\bibinfo {title} {Initial breakup of a small-diameter liquid jet by a high-speed gas stream},\ }\href@noop {} {\bibfield  {journal} {\bibinfo  {journal} {Journal of Fluid Mechanics}\ }\textbf {\bibinfo {volume} {497}},\ \bibinfo {pages} {405} (\bibinfo {year} {2003})}\BibitemShut {NoStop}%
\bibitem [{\citenamefont {Sharma}\ \emph {et~al.}(2021)\citenamefont {Sharma}, \citenamefont {Singh}, \citenamefont {Rao}, \citenamefont {Kumar},\ and\ \citenamefont {Basu}}]{subhamsharma2021shock}%
  \BibitemOpen
  \bibfield  {author} {\bibinfo {author} {\bibfnamefont {S.}~\bibnamefont {Sharma}}, \bibinfo {author} {\bibfnamefont {A.~P.}\ \bibnamefont {Singh}}, \bibinfo {author} {\bibfnamefont {S.~S.}\ \bibnamefont {Rao}}, \bibinfo {author} {\bibfnamefont {A.}~\bibnamefont {Kumar}},\ and\ \bibinfo {author} {\bibfnamefont {S.}~\bibnamefont {Basu}},\ }\bibfield  {title} {\bibinfo {title} {Shock induced aerobreakup of a droplet},\ }\href@noop {} {\bibfield  {journal} {\bibinfo  {journal} {Journal of Fluid Mechanics}\ }\textbf {\bibinfo {volume} {929}},\ \bibinfo {pages} {A27} (\bibinfo {year} {2021})}\BibitemShut {NoStop}%
\bibitem [{\citenamefont {Rao}\ and\ \citenamefont {Basu}(2026)}]{rao2026secondary}%
  \BibitemOpen
  \bibfield  {author} {\bibinfo {author} {\bibfnamefont {S.~J.}\ \bibnamefont {Rao}}\ and\ \bibinfo {author} {\bibfnamefont {S.}~\bibnamefont {Basu}},\ }\bibfield  {title} {\bibinfo {title} {Secondary atomization of droplets at extreme conditions},\ }\href@noop {} {\bibfield  {journal} {\bibinfo  {journal} {Annual Review of Fluid Mechanics}\ }\textbf {\bibinfo {volume} {58}},\ \bibinfo {pages} {83} (\bibinfo {year} {2026})}\BibitemShut {NoStop}%
\bibitem [{\citenamefont {Medipati}\ \emph {et~al.}(2025)\citenamefont {Medipati}, \citenamefont {Govardhan}, \citenamefont {Deivandran},\ and\ \citenamefont {Tropea}}]{Medipati_Govardhan_Deivandran_Tropea_2025}%
  \BibitemOpen
  \bibfield  {author} {\bibinfo {author} {\bibfnamefont {C.}~\bibnamefont {Medipati}}, \bibinfo {author} {\bibfnamefont {R.~N.}\ \bibnamefont {Govardhan}}, \bibinfo {author} {\bibfnamefont {S.}~\bibnamefont {Deivandran}},\ and\ \bibinfo {author} {\bibfnamefont {C.}~\bibnamefont {Tropea}},\ }\bibfield  {title} {\bibinfo {title} {Elliptic liquid jets in a supersonic cross-flow},\ }\href {https://doi.org/10.1017/jfm.2025.10317} {\bibfield  {journal} {\bibinfo  {journal} {Journal of Fluid Mechanics}\ }\textbf {\bibinfo {volume} {1014}},\ \bibinfo {pages} {A34} (\bibinfo {year} {2025})}\BibitemShut {NoStop}%
\bibitem [{\citenamefont {Marmottant}\ and\ \citenamefont {Villermaux}(2004)}]{marmottant2004spray}%
  \BibitemOpen
  \bibfield  {author} {\bibinfo {author} {\bibfnamefont {P.}~\bibnamefont {Marmottant}}\ and\ \bibinfo {author} {\bibfnamefont {E.}~\bibnamefont {Villermaux}},\ }\bibfield  {title} {\bibinfo {title} {On spray formation},\ }\href@noop {} {\bibfield  {journal} {\bibinfo  {journal} {Journal of fluid mechanics}\ }\textbf {\bibinfo {volume} {498}},\ \bibinfo {pages} {73} (\bibinfo {year} {2004})}\BibitemShut {NoStop}%
\bibitem [{\citenamefont {Singh}\ \emph {et~al.}(2020)\citenamefont {Singh}, \citenamefont {Kourmatzis}, \citenamefont {Gutteridge},\ and\ \citenamefont {Masri}}]{singh2020instability}%
  \BibitemOpen
  \bibfield  {author} {\bibinfo {author} {\bibfnamefont {G.}~\bibnamefont {Singh}}, \bibinfo {author} {\bibfnamefont {A.}~\bibnamefont {Kourmatzis}}, \bibinfo {author} {\bibfnamefont {A.}~\bibnamefont {Gutteridge}},\ and\ \bibinfo {author} {\bibfnamefont {A.}~\bibnamefont {Masri}},\ }\bibfield  {title} {\bibinfo {title} {Instability growth and fragment formation in air assisted atomization},\ }\href@noop {} {\bibfield  {journal} {\bibinfo  {journal} {Journal of Fluid Mechanics}\ }\textbf {\bibinfo {volume} {892}},\ \bibinfo {pages} {A29} (\bibinfo {year} {2020})}\BibitemShut {NoStop}%
\bibitem [{\citenamefont {Varkevisser}\ \emph {et~al.}(2024)\citenamefont {Varkevisser}, \citenamefont {Kooij}, \citenamefont {Villermaux},\ and\ \citenamefont {Bonn}}]{varkevisser2024effect}%
  \BibitemOpen
  \bibfield  {author} {\bibinfo {author} {\bibfnamefont {T.}~\bibnamefont {Varkevisser}}, \bibinfo {author} {\bibfnamefont {S.}~\bibnamefont {Kooij}}, \bibinfo {author} {\bibfnamefont {E.}~\bibnamefont {Villermaux}},\ and\ \bibinfo {author} {\bibfnamefont {D.}~\bibnamefont {Bonn}},\ }\bibfield  {title} {\bibinfo {title} {Effect of high wind speeds on droplet formation in sprays},\ }\href@noop {} {\bibfield  {journal} {\bibinfo  {journal} {Journal of Fluid Mechanics}\ }\textbf {\bibinfo {volume} {1000}},\ \bibinfo {pages} {A86} (\bibinfo {year} {2024})}\BibitemShut {NoStop}%
\bibitem [{\citenamefont {Ben-Yakar}\ and\ \citenamefont {Hanson}(2002)}]{benYakar2002ultra}%
  \BibitemOpen
  \bibfield  {author} {\bibinfo {author} {\bibfnamefont {A.}~\bibnamefont {Ben-Yakar}}\ and\ \bibinfo {author} {\bibfnamefont {R.}~\bibnamefont {Hanson}},\ }\bibfield  {title} {\bibinfo {title} {Ultra-fast-framing schlieren system for studies of the time evolution of jets in supersonic crossflows},\ }\href@noop {} {\bibfield  {journal} {\bibinfo  {journal} {Experiments in fluids}\ }\textbf {\bibinfo {volume} {32}},\ \bibinfo {pages} {652} (\bibinfo {year} {2002})}\BibitemShut {NoStop}%
\bibitem [{\citenamefont {Johnson}\ \emph {et~al.}(2023)\citenamefont {Johnson}, \citenamefont {Menon},\ and\ \citenamefont {Mazumdar}}]{johnson&menon&mazumdar2023digital}%
  \BibitemOpen
  \bibfield  {author} {\bibinfo {author} {\bibfnamefont {J.~A.}\ \bibnamefont {Johnson}}, \bibinfo {author} {\bibfnamefont {S.}~\bibnamefont {Menon}},\ and\ \bibinfo {author} {\bibfnamefont {Y.~C.}\ \bibnamefont {Mazumdar}},\ }\bibfield  {title} {\bibinfo {title} {Digital holography for investigating front-edge instabilities of liquid jets in supersonic crossflows},\ }in\ \href@noop {} {\emph {\bibinfo {booktitle} {AIAA SCITECH 2023 Forum}}}\ (\bibinfo {year} {2023})\ p.\ \bibinfo {pages} {0804}\BibitemShut {NoStop}%
\bibitem [{\citenamefont {Kashdan}\ \emph {et~al.}(2004)\citenamefont {Kashdan}, \citenamefont {Shrimpton},\ and\ \citenamefont {Whybrew}}]{kashdan2004two}%
  \BibitemOpen
  \bibfield  {author} {\bibinfo {author} {\bibfnamefont {J.~T.}\ \bibnamefont {Kashdan}}, \bibinfo {author} {\bibfnamefont {J.~S.}\ \bibnamefont {Shrimpton}},\ and\ \bibinfo {author} {\bibfnamefont {A.}~\bibnamefont {Whybrew}},\ }\bibfield  {title} {\bibinfo {title} {Two-phase flow characterization by automated digital image analysis. part 2: Application of pdia for sizing sprays},\ }\href@noop {} {\bibfield  {journal} {\bibinfo  {journal} {Particle \& Particle Systems Characterization: Measurement and Description of Particle Properties and Behavior in Powders and Other Disperse Systems}\ }\textbf {\bibinfo {volume} {21}},\ \bibinfo {pages} {15} (\bibinfo {year} {2004})}\BibitemShut {NoStop}%
\bibitem [{\citenamefont {Kourmatzis}\ and\ \citenamefont {Masri}(2015)}]{kourmatzis2015air}%
  \BibitemOpen
  \bibfield  {author} {\bibinfo {author} {\bibfnamefont {A.}~\bibnamefont {Kourmatzis}}\ and\ \bibinfo {author} {\bibfnamefont {A.}~\bibnamefont {Masri}},\ }\bibfield  {title} {\bibinfo {title} {Air-assisted atomization of liquid jets in varying levels of turbulence},\ }\href@noop {} {\bibfield  {journal} {\bibinfo  {journal} {Journal of Fluid Mechanics}\ }\textbf {\bibinfo {volume} {764}},\ \bibinfo {pages} {95} (\bibinfo {year} {2015})}\BibitemShut {NoStop}%
\bibitem [{\citenamefont {Sinha}\ \emph {et~al.}(2015)\citenamefont {Sinha}, \citenamefont {Prakash}, \citenamefont {Mohan},\ and\ \citenamefont {Ravikrishna}}]{sinha2015airblast}%
  \BibitemOpen
  \bibfield  {author} {\bibinfo {author} {\bibfnamefont {A.}~\bibnamefont {Sinha}}, \bibinfo {author} {\bibfnamefont {R.~S.}\ \bibnamefont {Prakash}}, \bibinfo {author} {\bibfnamefont {A.~M.}\ \bibnamefont {Mohan}},\ and\ \bibinfo {author} {\bibfnamefont {R.}~\bibnamefont {Ravikrishna}},\ }\bibfield  {title} {\bibinfo {title} {Airblast spray in crossflow--structure, trajectory and droplet sizing},\ }\href@noop {} {\bibfield  {journal} {\bibinfo  {journal} {International Journal of Multiphase Flow}\ }\textbf {\bibinfo {volume} {72}},\ \bibinfo {pages} {97} (\bibinfo {year} {2015})}\BibitemShut {NoStop}%
\bibitem [{\citenamefont {Prakash}\ \emph {et~al.}(2018)\citenamefont {Prakash}, \citenamefont {Sinha}, \citenamefont {Tomar},\ and\ \citenamefont {Ravikrishna}}]{suryaprakash2018liquid}%
  \BibitemOpen
  \bibfield  {author} {\bibinfo {author} {\bibfnamefont {R.~S.}\ \bibnamefont {Prakash}}, \bibinfo {author} {\bibfnamefont {A.}~\bibnamefont {Sinha}}, \bibinfo {author} {\bibfnamefont {G.}~\bibnamefont {Tomar}},\ and\ \bibinfo {author} {\bibfnamefont {R.}~\bibnamefont {Ravikrishna}},\ }\bibfield  {title} {\bibinfo {title} {Liquid jet in crossflow--effect of liquid entry conditions},\ }\href@noop {} {\bibfield  {journal} {\bibinfo  {journal} {Experimental Thermal and Fluid Science}\ }\textbf {\bibinfo {volume} {93}},\ \bibinfo {pages} {45} (\bibinfo {year} {2018})}\BibitemShut {NoStop}%
\bibitem [{\citenamefont {Mazallon}\ \emph {et~al.}(1999)\citenamefont {Mazallon}, \citenamefont {Dai},\ and\ \citenamefont {Faeth}}]{mazallon1999primary}%
  \BibitemOpen
  \bibfield  {author} {\bibinfo {author} {\bibfnamefont {J.}~\bibnamefont {Mazallon}}, \bibinfo {author} {\bibfnamefont {Z.}~\bibnamefont {Dai}},\ and\ \bibinfo {author} {\bibfnamefont {G.}~\bibnamefont {Faeth}},\ }\bibfield  {title} {\bibinfo {title} {Primary breakup of nonturbulent round liquid jets in gas crossflows},\ }\href@noop {} {\bibfield  {journal} {\bibinfo  {journal} {Atomization and Sprays}\ }\textbf {\bibinfo {volume} {9}} (\bibinfo {year} {1999})}\BibitemShut {NoStop}%
\bibitem [{\citenamefont {Li}\ and\ \citenamefont {Soteriou}(2016)}]{li&Soteriou2016high}%
  \BibitemOpen
  \bibfield  {author} {\bibinfo {author} {\bibfnamefont {X.}~\bibnamefont {Li}}\ and\ \bibinfo {author} {\bibfnamefont {M.~C.}\ \bibnamefont {Soteriou}},\ }\bibfield  {title} {\bibinfo {title} {High fidelity simulation and analysis of liquid jet atomization in a gaseous crossflow at intermediate weber numbers},\ }\href@noop {} {\bibfield  {journal} {\bibinfo  {journal} {Physics of Fluids}\ }\textbf {\bibinfo {volume} {28}} (\bibinfo {year} {2016})}\BibitemShut {NoStop}%
\bibitem [{\citenamefont {Schetz}\ and\ \citenamefont {Padhye}(1977)}]{schetz1977penetration}%
  \BibitemOpen
  \bibfield  {author} {\bibinfo {author} {\bibfnamefont {J.~A.}\ \bibnamefont {Schetz}}\ and\ \bibinfo {author} {\bibfnamefont {A.}~\bibnamefont {Padhye}},\ }\bibfield  {title} {\bibinfo {title} {Penetration and breakup of liquids in subsonic airstreams},\ }\href@noop {} {\bibfield  {journal} {\bibinfo  {journal} {AIAA Journal}\ }\textbf {\bibinfo {volume} {15}},\ \bibinfo {pages} {1385} (\bibinfo {year} {1977})}\BibitemShut {NoStop}%
\bibitem [{\citenamefont {Chandrasekhar}(1961)}]{chandrasekhar1961hydromagnetic}%
  \BibitemOpen
  \bibfield  {author} {\bibinfo {author} {\bibfnamefont {S.}~\bibnamefont {Chandrasekhar}},\ }\href@noop {} {\bibinfo {title} {Hydromagnetic and hydrodynamic stability, clarendon}} (\bibinfo {year} {1961})\BibitemShut {NoStop}%
\bibitem [{\citenamefont {Gowen}\ and\ \citenamefont {Perkins}(1953)}]{gowen1953drag}%
  \BibitemOpen
  \bibfield  {author} {\bibinfo {author} {\bibfnamefont {F.~E.}\ \bibnamefont {Gowen}}\ and\ \bibinfo {author} {\bibfnamefont {E.~W.}\ \bibnamefont {Perkins}},\ }\href@noop {} {\emph {\bibinfo {title} {Drag of circular cylinders for a wide range of Reynolds numbers and Mach numbers}}},\ \bibinfo {type} {Tech. Rep.}\ (\bibinfo {year} {1953})\BibitemShut {NoStop}%
\bibitem [{\citenamefont {Wu}\ \emph {et~al.}(1997)\citenamefont {Wu}, \citenamefont {Kirkendall}, \citenamefont {Fuller},\ and\ \citenamefont {Nejad}}]{wu1997breakup}%
  \BibitemOpen
  \bibfield  {author} {\bibinfo {author} {\bibfnamefont {P.-K.}\ \bibnamefont {Wu}}, \bibinfo {author} {\bibfnamefont {K.~A.}\ \bibnamefont {Kirkendall}}, \bibinfo {author} {\bibfnamefont {R.~P.}\ \bibnamefont {Fuller}},\ and\ \bibinfo {author} {\bibfnamefont {A.~S.}\ \bibnamefont {Nejad}},\ }\bibfield  {title} {\bibinfo {title} {Breakup processes of liquid jets in subsonic crossflows},\ }\href@noop {} {\bibfield  {journal} {\bibinfo  {journal} {Journal of Propulsion and power}\ }\textbf {\bibinfo {volume} {13}},\ \bibinfo {pages} {64} (\bibinfo {year} {1997})}\BibitemShut {NoStop}%
\bibitem [{\citenamefont {Lee}\ \emph {et~al.}(2007)\citenamefont {Lee}, \citenamefont {Aalburg}, \citenamefont {Diez}, \citenamefont {Faeth},\ and\ \citenamefont {Sallam}}]{lee&&Sallam_turbulentjet2007primary}%
  \BibitemOpen
  \bibfield  {author} {\bibinfo {author} {\bibfnamefont {K.}~\bibnamefont {Lee}}, \bibinfo {author} {\bibfnamefont {C.}~\bibnamefont {Aalburg}}, \bibinfo {author} {\bibfnamefont {F.~J.}\ \bibnamefont {Diez}}, \bibinfo {author} {\bibfnamefont {G.~M.}\ \bibnamefont {Faeth}},\ and\ \bibinfo {author} {\bibfnamefont {K.~A.}\ \bibnamefont {Sallam}},\ }\bibfield  {title} {\bibinfo {title} {Primary breakup of turbulent round liquid jets in uniform crossflows},\ }\href@noop {} {\bibfield  {journal} {\bibinfo  {journal} {AIAA journal}\ }\textbf {\bibinfo {volume} {45}},\ \bibinfo {pages} {1907} (\bibinfo {year} {2007})}\BibitemShut {NoStop}%
\bibitem [{\citenamefont {Villermaux}(2007)}]{villermaux2007fragmentation}%
  \BibitemOpen
  \bibfield  {author} {\bibinfo {author} {\bibfnamefont {E.}~\bibnamefont {Villermaux}},\ }\bibfield  {title} {\bibinfo {title} {Fragmentation},\ }\href@noop {} {\bibfield  {journal} {\bibinfo  {journal} {Annu. Rev. Fluid Mech.}\ }\textbf {\bibinfo {volume} {39}},\ \bibinfo {pages} {419} (\bibinfo {year} {2007})}\BibitemShut {NoStop}%
\end{thebibliography}
\end{document}